\documentclass[aps, prl, amsfonts, amssymb, reprint, twoside, superscriptaddress]{revtex4-2}
\usepackage[english]{babel}
\usepackage[utf8]{inputenc}
\usepackage{mathtools}
\usepackage{physics}
\usepackage{dsfont}
\usepackage{braket}
\usepackage[pdftex, hidelinks, pdftitle={Logarithmically bounded entanglement in asymmetrically constrained quantum circuits}, pdfauthor={M. Müllenbach, T. Bienaimé, S. Whitlock}]{hyperref}
\usepackage[capitalise]{cleveref}
\usepackage{graphicx}

\renewcommand{\selectlanguage}[1]{}

\begin{document}
\title{Logarithmically bounded entanglement in asymmetrically constrained quantum circuits}

\author{Maximilian Müllenbach}
\author{Tom Bienaimé}
\author{Shannon Whitlock}
\thanks{Contact author: whitlock@unistra.fr}
\affiliation{European Center for Quantum Sciences (CESQ-ISIS, UMR7006), University of Strasbourg and CNRS, 23 Rue du Loess, 67200 Strasbourg, France}

\date{December 30, 2026}

\begin{abstract}
The operator Schmidt rank of a time-evolution operator bounds the classical cost of simulating any product state, but generically grows exponentially. We prove that it is at most quadratic in system size at all times, for any gate and without disorder, in circuits that update a qubit only if its left neighbor is excited and its right is not. Frozen domain walls leave one mobile kink per segment, so product states stay logarithmically entangled. If a non-diagonal gate has a unit eigenvalue, entangled dark states render the fragmentation quantum, leaving a memory robust to random gate order.
\end{abstract}

\maketitle

\begin{figure*}[t]
    \centering
    \includegraphics[scale=1]{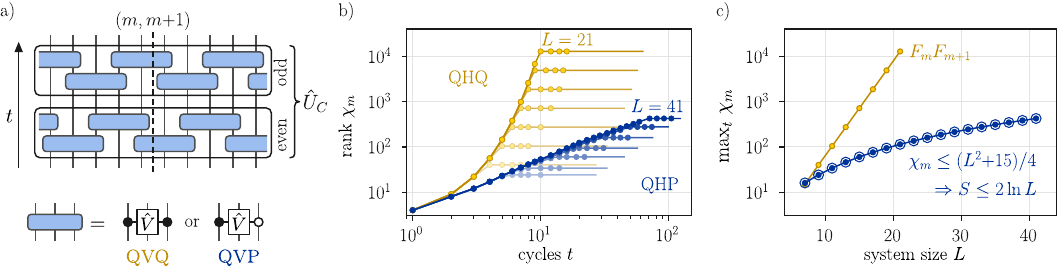}
    \caption{\textbf{Logarithmic entanglement bound.} \textbf{(a)} Brickwork circuit of QVQ or QVP gates. Time-evolution through one cycle of gates is given by $\hat U_C$, and the dashed line marks the cut $(m,m+1)$. \textbf{(b)} Operator Schmidt rank $\chi_m$ of $\hat U_C(t)=\hat U_C^t$ at the central cut, $m=(L+1)/2$, for $\hat V=\hat H$ at $L=9,11,\dots,21$ (QHQ) and $L=9,11,15,19,25,33,41$ (QHP), light to dark. \textbf{(c)} Maximum of $\chi_m$ over time for $\hat V=\hat H$ (dots) and, for QVP, independent random gates $\hat V_i(t)$ (rings). The saturation value grows exponentially, as $F_mF_{m+1}$ with the Fibonacci numbers $F_m$, for QHQ but only quadratically for QVP.}
    \label{fig:ent}
\end{figure*}

The classical cost of simulating quantum many-body dynamics generally depends on the initial state. An upper limit for all product states at once is set by the operator Schmidt rank $\chi$ of the time-evolution operator $\hat U(t)$, i.e., the smallest number of product operators $\hat A\otimes\hat B$ across a cut that sum to $\hat U(t)$, maximized over all cuts of the system \cite{zanardi_entanglement_2001,nielsen_quantum_2003}. The rank $\chi$ is the bond dimension of the exact matrix product operator (MPO) of $\hat U(t)$ and a small $\chi$ makes the dynamics easy to simulate from any product state \cite{dubail_entanglement_2017,zhou_operator_2017}. Generically, $\chi$ grows exponentially in time \cite{zhang_density_2017,pal_entangling_2018} until it saturates at a value exponential in system size $L$. This follows from the operator entanglement entropy of $\hat U(t)$, which bounds $\ln\chi$ from below and grows linearly in time \cite{dubail_entanglement_2017,zhou_operator_2017,pal_entangling_2018,jonay_coarse-grained_2018}, even in integrable systems \cite{pal_entangling_2018}. Disorder in space \cite{zhou_operator_2017,lezama_power-law_2019,dubail_entanglement_2017,pain_entanglement_2024,thakur_logarithmic_2025} or, for free fermions, in time \cite{tonetto_free_2026} slows the growth of this entropy, but $\chi$ itself can remain exponentially large. Here, we show that a kinetic constraint alone can bound $\chi$ polynomially in system size $L$, at all times, for arbitrary gates and with excitations remaining mobile.

Kinetic constraints can break ergodicity without disorder and fragment the Hilbert space into exponentially many dynamically disconnected subspaces, called Krylov sectors \cite{sala_ergodicity_2020,khemani_localization_2020,moudgalya_quantum_2022}. This Hilbert space fragmentation can follow from the conservation of charge and dipole moment \cite{sala_ergodicity_2020,khemani_localization_2020} or directly from local constraints that leave certain patterns of neighboring sites invariant \cite{wilkinson_exact_2020,zhao_observation_2025}. It has been observed in tilted Fermi- and Bose-Hubbard systems \cite{scherg_observing_2021,adler_observation_2024} and in Rydberg arrays \cite{zhao_observation_2025}. The frozen patterns act as walls between independent active regions, whose positions and lengths depend on the initial state. Fragmentation alone does not bound $\chi$, since long active regions can thermalize internally \cite{hahn_information_2021,zhao_observation_2025} or host ballistic, interacting quasiparticles, as in the Floquet-PXP model \cite{wilkinson_exact_2020}. A bound on $\chi$ thus requires a constraint that restricts the dynamics within every active region, however long it is.

In this Letter, we show that an asymmetric constraint on the nearest neighbors produces the rare case of a small polynomially bounded operator Schmidt rank $\chi$. We consider two constraints. An arbitrary non-diagonal gate $\hat V$ acts on a qubit only when its left neighbor is excited and its right neighbor is either excited as well (symmetric constraint, as in the Floquet-PXP model up to a global spin flip) or not excited (asymmetric constraint). Both constraints leave certain patterns of neighboring qubits invariant, and these frozen walls fragment the Hilbert space and cut the chain into segments. Under the symmetric constraint, the state space of a segment grows exponentially with its length \cite{wilkinson_exact_2020}, and $\chi$ grows exponentially with $L$ for the Hadamard gate $\hat V=\hat{H}$. By contrast, a segment of the asymmetric circuit hosts a single mobile kink, however long it is. The asymmetric constraint thus reduces the interacting many-body dynamics to independent single-particle segments for every $\hat V$. The absence of interactions between quasiparticles alone would not suffice, since $\chi$ grows exponentially even for free fermions \cite{pal_entangling_2018}. We prove that $\chi$ is bounded by $\mathcal{O}(L^2)$ at all times, for any gate and gate order, and that the entanglement entropy of any evolved product state never exceeds $\ln(L+1)$. The bound extends to continuous-time Hamiltonians with this constraint \cite{valencia-tortora_rydberg_2024,maity2024kinetically,chen_area-law_2025}. Circuits with related constraints have already been realized, namely the Floquet-PXP model in Rydberg arrays \cite{white_quantum_2026} and gates that act if exactly one neighbor is excited on superconducting qubits \cite{jones_small-world_2022}. The asymmetric constraint requires, in addition, that the gates distinguish the left from the right neighbor. As a second result, we show that the segments host entangled dark states whenever $\hat V$ has a unit eigenvalue, which render the fragmentation quantum \cite{moudgalya_hilbert_2022}. They leave a measurable memory of the initial magnetization that survives a random gate order.

\textit{Model.---}We consider an open one-dimensional chain of $L$ qubits, in which each qubit $i$ is updated by a single-site unitary $\hat V$ under kinetic constraints on the states of its neighbors $i-1$ and $i+1$ \cite{hillberry_entangled_2021,ney_entanglement_2022}. The constraints are encoded in binary coefficients $c_{mn}\in\{0,1\}$ and evaluated by the projectors $\hat P^{(m)}=\ket{m}\!\bra{m}$, abbreviated as $\hat P=\hat P^{(0)}$ for the ground and $\hat Q=\hat P^{(1)}$ for the excited state, in the three-site update unitary
\begin{align}
    \hat{U}_i = \sum_{m,n=0}^1{\hat{P}^{(m)}_{i-1}\hat{V}^{c_{mn}}_i\hat{P}^{(n)}_{i+1}},
\end{align}
which is applied in an even-odd brickwork pattern [\cref{fig:ent}(a)], evolving the state $\ket{\psi(t)}$ as
\begin{align}
    \ket{\psi(t+1)} =\hat{U}_C \ket{\psi(t)},\quad \hat{U}_C \coloneqq \prod_{i\ \mathrm{odd}}{\hat{U}_i}\prod_{j\ \mathrm{even}}{\hat{U}_j}.
\end{align}
Beyond the chain ends, virtual neighbors are fixed in $\ket{0}$. The operator $\hat U_C$ constitutes one cycle of a quantum cellular automaton (QCA) \cite{farrelly_review_2020,piroli_quantum_2020}, which we associate with a Wolfram rule number fixing the coefficients $c_{mn}$ \cite{wolfram1983statistical}. Different schemes for implementing QCA have been proposed and realized with Rydberg atoms \cite{wintermantel_unitary_2020,white_quantum_2026}, superconducting qubits \cite{jones_small-world_2022}, trapped ions \cite{huerta_alderete_quantum_2020}, and photons \cite{suprano_photonic_2024}. For $\hat V=\hat X$, each gate is a classical update in which site $i$ flips if and only if $c_{s_{i-1}s_{i+1}}=1$, and listing the new value of site $i$ for the eight neighborhoods $s_{i-1}s_is_{i+1}=111,110,\dots,000$ gives the rule number in binary. We focus on the rules in which the update occurs for a single neighborhood configuration, namely the symmetric rules 201 (PVP, a generalization of the PXP model describing Rydberg chains under nearest-neighbor blockade \cite{bernien_probing_2017,turner_weak_2018}) and 108 (QVQ) and the asymmetric rule 156 (QVP) with its mirror image 198 (PVQ). If all sites are updated at once, as in Refs.~\cite{inokuchi_behaviors_1998,merbis_operator_2024,fuks_solving_2025}, rules 108 and 156 are irreversible and define different classical dynamics. For concreteness, we employ the $\hat X$ gate, which permutes basis states, and the Hadamard gate $\hat H$, which adds coherent branching and whose doubly controlled version is non-Clifford, and write, e.g., QHP for rule 156 with $\hat V=\hat H$. Wherever a result extends beyond these two gates, we state it for a general, but non-diagonal, gate $\hat V=e^{i\alpha}\hat R$ with $\hat R\in SU(2)$, where the phase $\alpha$ is physical, since the gate is controlled.

\textit{Frozen walls.---}Under the QVP constraint, a 01 domain wall is invariant, since its 0 has an excited right neighbor and its 1 an unexcited left neighbor. Walls are thus static for every $\hat V$ and partition the chain into isolated segments. Each segment of length $l$ between two static walls contains no further 01 pattern and thus hosts a single kink (10 pattern), and its Hilbert space is spanned by the kink position states $\ket{x}=\ket{1^x0^{l-x}}$ with $x=0,\dots,l$, reducing the dimension from $2^l$ to $l+1$. We define the wall projector $\Pi_{\{w\}}$ as the projector onto all basis states with 01 walls at the positions $\{w\}$ and nowhere else. These projectors commute with every gate, so that, for generic $\hat V$, any Krylov sector is uniquely labeled by its configuration $\{w\}$ of static domain walls. They factorize any gate product, such as $\hat U_C(t)$, over possible static wall configurations and segments $s$ as
\begin{align}
    \hat{U}_C(t) = \sum_{\{w\}} \Pi_{\{w\}} \left( \bigotimes_{s} \hat u_{s}(t) \right) \Pi_{\{w\}}.
    \label{eq:factorization}
\end{align}
The asymmetric constraint of any many-body Floquet-QVP model thus produces an emergent fragmentation into independently evolving single-particle modes.

The symmetric models fragment as well, since the patterns 00 (QVQ), 11 (PVP), 01 (QVP) and 10 (PVQ) are invariant. The number $n_{\mathrm{s}}$ of Krylov sectors and the largest sector dimension $D_{\mathrm{max}}$ both grow exponentially with $L$, as $1.755^L$ and $\phi^L$ for the symmetric and as $\phi^L$ and $1.320^L$ for the asymmetric rules, with $\phi$ the golden ratio (SM~I~\cite{SM}). These scalings hold for every $\hat V$ that is neither diagonal, where states are trivially frozen, nor anti-diagonal, such as $\hat X$, for which sectors split further into classical permutation cycles. Fragmentation alone therefore does not distinguish the two constraints. Whereas the largest sector of the symmetric models is the exponentially large space without invariant pairs \cite{wilkinson_exact_2020}, the Floquet-QVP subspace without 01 domain walls contains only the $L+1$ single-particle kink states $\ket{1\dots10\dots0}$.

\begin{figure}[t]
    \centering
    \includegraphics[scale=1]{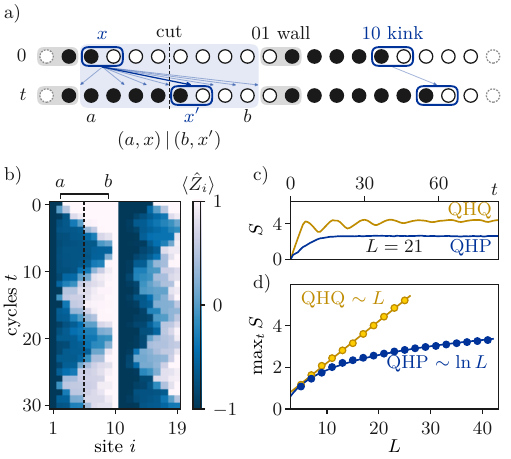}
    \caption{\textbf{Single-kink mechanism.} \textbf{(a)} Frozen 01 walls split the chain into segments with one mobile 10 kink each. For a kink moving from $x$ to $x'$ across the cut, the operators on either side are labeled by $(a,x)$ and $(b,x')$, with $a$, $b$ the ends of the segment, and a counting argument (SM~II~B~\cite{SM}) gives the precise bound \cref{eq:bound}. \textbf{(b)} Magnetization $\langle\hat Z_i(t)\rangle$ for the initial state displayed in (a) under QHP, whose walls form two independent segments, with the cut of (a) dashed. \textbf{(c)} Half-chain entanglement entropy $S(t)$ at $L=21$, for each model starting from the uniform product state that maximizes it. \textbf{(d)} Maximum of $S$ over uniform product states and time, with linear (QHQ) and logarithmic (QHP) fits. The single kink per segment limits the entanglement of QHP to $S\leq\ln(L+1)$, whereas it grows extensively for QHQ.}
    \label{fig:mpo}
\end{figure}

\textit{Logarithmic entanglement growth.---}Across the cut $(m,m+1)$ between the subsystems $\mathcal A=\{1,\dots,m\}$ and $\mathcal B=\{m+1,\dots,L\}$, the evolution operator has the operator Schmidt decomposition \cite{zanardi_entanglement_2001,nielsen_quantum_2003}
\begin{align}
    \frac{\hat U_C(t)}{2^{L/2}}=\sum_{\nu=1}^{\chi_m}\sqrt{\lambda_\nu}\,\hat A_\nu\otimes\hat B_\nu,
    \label{eq:osd}
\end{align}
with $\lambda_\nu>0$, $\sum_{\nu=1}^{\chi_m}\lambda_\nu=1$ and orthonormal operators $\hat A_\nu$ on $\mathcal A$ and $\hat B_\nu$ on $\mathcal B$. The number of terms $\chi_m$ is the operator Schmidt rank at this cut, and $S_{\rm op}=-\sum_\nu\lambda_\nu\ln\lambda_\nu\leq\ln\chi_m$ is the operator entanglement entropy. It must be distinguished from the operator entanglement of local observables in the Heisenberg picture \cite{prosen_operator_2007,dubail_entanglement_2017,alba_operator_2019,tan2026logarithmic,pozsgay2026growth}. Our main result is that the operator Schmidt rank $\chi_m(t)$ of $\hat U_C(t)$ is bounded by a polynomial in $L$ and grows only polynomially in time for the asymmetric constraint [\cref{fig:ent}(b,c)]. Counting arguments bound it and $\chi=\max_m\chi_m$ for every gate and at all times by
\begin{align}
    \chi_m &\leq L+1+\min\left\{m(m-1),2+(L-m)(L-m-1)\right\}\nonumber\\
    &\leq (L^2+15)/4
    \label{eq:bound}
\end{align}
for odd $L$ and by $(L^2+2L+4)/4$ for even $L$ (see proof in SM~II~B~\cite{SM}). Since it relies only on the static walls, the bound holds for any product of QVP-controlled gates, even with site- and time-varying $\hat V_i$ applied in any order. A wall built into the gates, by contrast, bounds the Schmidt rank of evolved product states only at its fixed position \cite{kovacs2026causally}. The bound also holds for the Hamiltonian analogs \cite{valencia-tortora_rydberg_2024,maity2024kinetically,chen_area-law_2025} (see SM~II~C~\cite{SM}), including the model of Ref.~\cite{chen_area-law_2025}, whose single-kink eigenstates obey an area law. Physically, at most one mobile kink carries information across a cut [\cref{fig:mpo}(a,b)], and all that remains free is where its segment begins and ends and where the kink sits. The gates only decide which of these $\mathcal{O}(L^2)$ operators are generated. This sharpens the observation that entanglement in shattered systems is limited by the active region straddling the cut \cite{khemani_localization_2020} into a polynomial bound, although active regions are unbounded.

As a consequence, the evolution multiplies the Schmidt rank of any state across the cut $(m,m+1)$ by at most $\chi_m$. The operator entanglement entropy of $\hat U_C(t)$ and the entanglement entropy of any evolved product state therefore obey $S_{\rm op},S\leq\ln\chi_m<2\ln L$, and for product states the counting further sharpens to $S\leq\ln(L+1)$ (SM~II~D~\cite{SM}). Computational basis states fix the walls and gain at most $\ln2$, so the bound matters for superpositions of wall configurations. Combined with the light cone of the brickwork circuit, the same counting shows that $\chi_m$ grows at most quadratically in $t$ for every gate, so that $S\leq2\ln t+\mathcal{O}(1)$, without disorder (SM~II~E~\cite{SM}).

We compare these bounds with numerics for $\hat V=\hat H$ at the central cut. The rank $\chi_m$ saturates the quadratic bound for QHP, whereas for QHQ it saturates at the exponentially large value $F_mF_{m+1}\sim\phi^L$ [\cref{fig:ent}(b,c)]. The entanglement generated from product states shows the same contrast [\cref{fig:mpo}(c)]. Maximized over uniform product states and time, it grows linearly in $L$ for QHQ but only as $\ln L$ for QHP [\cref{fig:mpo}(d)]. The operator entanglement entropy $S_{\rm op}$ weights all basis states equally and misses this difference, since long active regions around the cut are exponentially rare (SM~II~F~\cite{SM}).

\textit{Single-kink dynamics and dark states.---}The constraints are trivially evaluated on the kink states, so that the controlled gate $\hat U_i$ acts as $\hat V$ on $\mathrm{span}\{\ket{i-1},\ket{i}\}$ and as the identity elsewhere. Writing $\hat V=e^{i\alpha}\hat R$ with $\hat R=\begin{psmallmatrix}a&-\bar b\\ b&\bar a\end{psmallmatrix}\in SU(2)$, the kink stays in place with an amplitude $\propto |a|$ and hops by one site with an amplitude $\propto |b|$ at each gate. The segment evolution $\hat u_s$ is a brickwork of these elementary moves over the even and odd bonds of the kink positions, i.e., a staggered quantum walk \cite{patel2005quantum}, invariant under translations by two sites. Defining a unit cell over the positions $(2n,2n+1)$, we find that the quasienergies $\epsilon$, $\hat u_s\ket{\psi}=e^{-i\epsilon}\ket{\psi}$, and Bloch momenta $k$ obey the dispersion relation (see SM~III~\cite{SM})
\begin{align}
    \cos(\epsilon+2\alpha)=|a|^2+|b|^2\cos(k-2\arg b),
    \label{eq:dispersion}
\end{align}
which reduces to $\cos\epsilon=(\cos k-1)/2$ for the Hadamard gate and to $\cos\epsilon=\cos k$ for the $\hat X$ gate. The band features a gap, which closes only for anti-diagonal gates ($a=0$) such as $\hat X$, and the kink spreads ballistically at group velocities up to $2|b|$ sites per cycle.

\begin{figure}[t]
    \centering
    \includegraphics[scale=1]{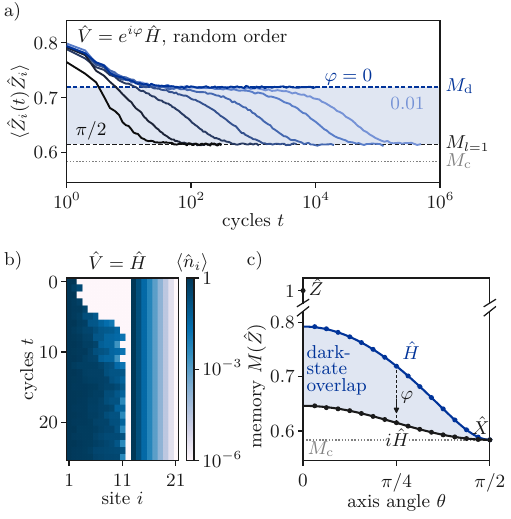}
    \caption{\textbf{Memory from quantum fragmentation.} \textbf{(a)} Infinite-temperature autocorrelation $\langle\hat Z_i(t)\hat Z_i\rangle$ ($L=21$, bulk average, 50 runs) under random gate order, averaged over the two consecutive cycles $t$ and $t+1$. The horizontal lines show the Mazur bounds, $M_{\rm c}$ from the classical wall fragmentation only, $M_{l=1}$ adding the single-qubit precession in the segments of length $l=1$, and $M_{\rm d}$ adding the dark states. With a phase $\hat V=e^{i\varphi}\hat H$ ($\varphi=0,0.01,0.02,0.05,0.1,0.2,0.5,\pi/2$), the memory decays to $M_{l=1}$ for any $\varphi>0$ with a decay time $\tau\propto\varphi^{-2}$ at small $\varphi$. The excess $M_{\rm d}-M_{l=1}$ is carried by the entangled dark states. \textbf{(b)} Occupation $\langle\hat n_i(t)\rangle=(1-\langle\hat Z_i(t)\rangle)/2$ under QHP with random gate order ($L=21$, one realization) for an active segment next to a segment in the dark state $\ket{d}$ with $r=\sqrt{2}-1$. The kink spreads, while the dark-state profile $\propto r^{2x}$ stays frozen. \textbf{(c)} Late-time memory $M(\hat Z)$ against the axis angle $\theta$ of $\hat V=\cos\theta\,\hat Z+\sin\theta\,\hat X$ (blue, with dark states) and $i\hat V$ (black, without). The dark-state excess persists for all $\theta$ except at $\hat Z$ and $\hat X$. The lines are analytic Mazur bound calculations and the dots the late-time average of the numerical autocorrelation over cycles $1000$ to $2000$, or $2000$ to $4000$ at $\theta=\pi/32$ (50 runs under random gate order, error bars smaller than the symbols).}
    \label{fig:quantum_fragmentation_1col}
\end{figure}

If a non-diagonal $\hat V$ has a unit eigenvalue, with eigenvector $\propto(1,r)^T$, one eigenstate is invariant under every gate individually. It is given by the superposition
\begin{align}
    \ket{d}=\mathcal{N}^{-1/2}\sum_{x=0}^{l}r^x\ket{x},\quad \mathcal{N}=\sum_{x=0}^{l}|r|^{2x},
\end{align}
which reproduces the eigenvector at each pair of neighboring kink positions. This dark state is stationary under time evolution [\cref{fig:quantum_fragmentation_1col}(b)] and lies at $\epsilon=0$ in the spectrum. It is localized at the left (right) wall for $|r|<1$ ($|r|>1$), as for the $\hat H$ gate with $r=\sqrt{2}-1$, or uniform for $|r|=1$, as for the $\hat X$ gate. For $l\geq2$, the dark state is entangled with Schmidt rank 2 across every cut within the segment and is the basis of quantum fragmentation.

\textit{Quantum fragmentation and memory.---}Since $\ket{d}$ is invariant under every gate, the dark-state projectors $\ket{d_j}\bra{d_j}$ of all segments $j$ are conserved, independently of the gate order, in addition to the wall projectors $\Pi_{\{w\}}$. These conserved quantities leave a direct signature in the infinite-temperature autocorrelation $\langle\hat Z_i(t)\hat Z_i\rangle$ [\cref{fig:quantum_fragmentation_1col}(a)], whose long-time value is bounded from below by the Mazur bound~\cite{mazur_non-ergodicity_1969,suzuki_ergodicity_1971} of the conserved quantities taken into account. Under random gate order, the memory of the Hadamard gate hits the bound $M_{\rm d}=0.72$, which includes the dark-state projectors, above the value $M_{\rm c}=0.58$ of the Krylov projectors $\Pi_{\{w\}}$ alone. A phase, $\hat V=e^{i\varphi}\hat H$, removes the unit eigenvalue, and the memory decays to the bound $M_{l=1}=0.61$ on a time scale that we find to grow as $\tau\propto\varphi^{-2}$ at small $\varphi$. This bound includes the spectral projectors of $\hat V$ on segments of length $l=1$, whose two kink states differ on a single qubit, so that these projectors are product operators. The remaining $0.10$ of the Hadamard memory is carried by the entangled dark states. The Mazur bounds follow from an explicit formula (SM~IV~E~\cite{SM}) and agree with the late-time numerics for every axis angle $\theta$ of $\hat V=\cos\theta\,\hat Z+\sin\theta\,\hat X$ [\cref{fig:quantum_fragmentation_1col}(c)]. The dark-state excess persists for every $\theta$ except at $\hat Z$, where all states are frozen, and at $\hat X$, whose uniform dark state ($|r|=1$) adds nothing to $M(\hat Z)$, so a measurable memory requires $|r|\neq1$ or an average over different observables. As a conserved quantity of the gate algebra, this memory persists under random gate order and signals quantum fragmentation.

Fragmentation is conveniently described in terms of bond and commutant algebras \cite{moudgalya_hilbert_2022}. For a Floquet circuit, the bond algebra is generated by the individual gates, so that its commutant collects the operators conserved gate by gate and hence independently of the gate order. Fragmentation is quantum if no product basis diagonalizes a maximal Abelian subalgebra of the commutant, which does not require the commutant to be non-Abelian \cite{li2023hilbert}. With the wall projectors adjoined, the commutant $\mathcal{C}$ of the Floquet-QVP model is Abelian (SM~IV~\cite{SM}). With a unit eigenvalue, it is spanned by projectors onto products of segments, each either in its dark state or orthogonal to it, and grows as $\dim\mathcal{C}\sim1.839^L$. The entangled dark states render the fragmentation quantum, moreover strongly so in the sense of Ref.~\cite{zhou_quantum_2026}. Without a unit eigenvalue, only the spectral projectors of $\hat V$ on segments of length $l=1$ remain, which are product operators, and the fragmentation is classical with $\dim\mathcal{C}\sim1.722^L$. Quantum fragmentation thus requires each $\hat U_i-\mathds{1}$ to annihilate a superposition of two kink states, i.e., $\hat V$ to have a unit eigenvalue. This parallels the rank-deficient generators used to construct quantum fragmented Hamiltonians by design \cite{zhou_quantum_2026,han_quantum_2026}, but here the rank deficiency is not built in. It is a single condition on $\hat V$, met on the sheet $\mathrm{Re}\,a=\cos\alpha$, while the classical constraint alone fixes the wall sectors. Tuning the conditional phase, e.g., $\alpha=\pi/2+\varphi$ for $\hat V=e^{i\varphi}\hat H$ [\cref{fig:quantum_fragmentation_1col}(a)], thus switches between quantum and classical fragmentation, $\dim\mathcal{C}\sim1.839^L$ and $1.722^L$, and the memory between $M_{\rm d}$ and $M_{l=1}$, while leaving the bound on $\chi_m$ unchanged.

\textit{Conclusion.---}An asymmetric kinetic constraint alone, without disorder and for arbitrary gates and gate orders, bounds the operator Schmidt rank of $\hat U_C(t)$ by $\mathcal{O}(L^2)$ at all times, since it leaves a single mobile excitation in every segment, however long. The entanglement entropy of any evolved product state is thus at most $\ln(L+1)$. It is the asymmetry of the constraint, not fragmentation itself, that bounds the complexity of the dynamics. When $\hat V$ has a unit eigenvalue, as the Hadamard gate does, entangled dark states render the fragmentation quantum and leave a memory of the initial magnetization that persists under random gate order. Tuning the conditional phase switches this memory on and off without changing the classical Krylov sectors. The Hamiltonian analogs \cite{valencia-tortora_rydberg_2024,maity2024kinetically,chen_area-law_2025} are, by contrast, classically fragmented, since their constrained flips have no zero eigenvalue. Only the model of Ref.~\cite{valencia-tortora_rydberg_2024} can be tuned to host uniform dark states, outside the regime studied there and without a memory in $\hat Z$ (SM~II~C~\cite{SM}). Both results are within reach of platforms with site-resolved gate control \cite{white_quantum_2026,jones_small-world_2022}. Since the exact MPO remains small at any depth, these circuits can serve as classically verifiable benchmarks for quantum processors beyond the Clifford regime, at depths where generic circuits can no longer be simulated.

\begin{acknowledgments}
\textit{Acknowledgments.}---We thank J.~Dubail for helpful discussions and comments on the manuscript, and J.~Schachenmayer, K.~Klobas, H.~Weimer, A.~Baishya and J.~Chen for helpful discussions. M.~Müllenbach acknowledges funding by the European Union H2021 MSCA Doctoral Network QLUSTER (Grant No. 101072964). S.~Whitlock acknowledges a state grant managed by the French National Research Agency under the Investments of the Future Program with the reference ANR-21-ESRE-0032 ``aQCess - Atomic Quantum Computing as a Service'' and support from the Institut Universitaire de France (IUF). The authors would like to acknowledge the High Performance Computing Center of the University of Strasbourg for supporting this work by providing scientific support and access to computing resources. Part of the computing resources were funded by the Equipex Equip@Meso project (Programme Investissements d'Avenir) and the CPER Alsacalcul/Big Data.
\end{acknowledgments}

\bibliography{references,SM_note}

\begin{thebibliography}{50}%
\makeatletter
\providecommand \@ifxundefined [1]{%
 \@ifx{#1\undefined}
}%
\providecommand \@ifnum [1]{%
 \ifnum #1\expandafter \@firstoftwo
 \else \expandafter \@secondoftwo
 \fi
}%
\providecommand \@ifx [1]{%
 \ifx #1\expandafter \@firstoftwo
 \else \expandafter \@secondoftwo
 \fi
}%
\providecommand \natexlab [1]{#1}%
\providecommand \enquote  [1]{``#1''}%
\providecommand \bibnamefont  [1]{#1}%
\providecommand \bibfnamefont [1]{#1}%
\providecommand \citenamefont [1]{#1}%
\providecommand \href@noop [0]{\@secondoftwo}%
\providecommand \href [0]{\begingroup \@sanitize@url \@href}%
\providecommand \@href[1]{\@@startlink{#1}\@@href}%
\providecommand \@@href[1]{\endgroup#1\@@endlink}%
\providecommand \@sanitize@url [0]{\catcode `\\12\catcode `\$12\catcode
  `\&12\catcode `\#12\catcode `\^12\catcode `\_12\catcode `\%12\relax}%
\providecommand \@@startlink[1]{}%
\providecommand \@@endlink[0]{}%
\providecommand \url  [0]{\begingroup\@sanitize@url \@url }%
\providecommand \@url [1]{\endgroup\@href {#1}{\urlprefix }}%
\providecommand \urlprefix  [0]{URL }%
\providecommand \Eprint [0]{\href }%
\providecommand \doibase [0]{https://doi.org/}%
\providecommand \selectlanguage [0]{\@gobble}%
\providecommand \bibinfo  [0]{\@secondoftwo}%
\providecommand \bibfield  [0]{\@secondoftwo}%
\providecommand \translation [1]{[#1]}%
\providecommand \BibitemOpen [0]{}%
\providecommand \bibitemStop [0]{}%
\providecommand \bibitemNoStop [0]{.\EOS\space}%
\providecommand \EOS [0]{\spacefactor3000\relax}%
\providecommand \BibitemShut  [1]{\csname bibitem#1\endcsname}%
\let\auto@bib@innerbib\@empty
\bibitem [{\citenamefont {Zanardi}(2001)}]{zanardi_entanglement_2001}%
  \BibitemOpen
  \bibfield  {author} {\bibinfo {author} {\bibfnamefont {P.}~\bibnamefont
  {Zanardi}},\ }\bibfield  {title} {\bibinfo {title} {Entanglement of quantum
  evolutions},\ }\href {https://doi.org/10.1103/PhysRevA.63.040304} {\bibfield
  {journal} {\bibinfo  {journal} {Phys. Rev. A}\ }\textbf {\bibinfo {volume}
  {63}},\ \bibinfo {pages} {040304} (\bibinfo {year} {2001})}\BibitemShut
  {NoStop}%
\bibitem [{\citenamefont {Nielsen}\ \emph {et~al.}(2003)\citenamefont
  {Nielsen}, \citenamefont {Dawson}, \citenamefont {Dodd}, \citenamefont
  {Gilchrist}, \citenamefont {Mortimer}, \citenamefont {Osborne}, \citenamefont
  {Bremner}, \citenamefont {Harrow},\ and\ \citenamefont
  {Hines}}]{nielsen_quantum_2003}%
  \BibitemOpen
  \bibfield  {author} {\bibinfo {author} {\bibfnamefont {M.~A.}\ \bibnamefont
  {Nielsen}}, \bibinfo {author} {\bibfnamefont {C.~M.}\ \bibnamefont {Dawson}},
  \bibinfo {author} {\bibfnamefont {J.~L.}\ \bibnamefont {Dodd}}, \bibinfo
  {author} {\bibfnamefont {A.}~\bibnamefont {Gilchrist}}, \bibinfo {author}
  {\bibfnamefont {D.}~\bibnamefont {Mortimer}}, \bibinfo {author}
  {\bibfnamefont {T.~J.}\ \bibnamefont {Osborne}}, \bibinfo {author}
  {\bibfnamefont {M.~J.}\ \bibnamefont {Bremner}}, \bibinfo {author}
  {\bibfnamefont {A.~W.}\ \bibnamefont {Harrow}},\ and\ \bibinfo {author}
  {\bibfnamefont {A.}~\bibnamefont {Hines}},\ }\bibfield  {title} {\bibinfo
  {title} {Quantum dynamics as a physical resource},\ }\href
  {https://doi.org/10.1103/PhysRevA.67.052301} {\bibfield  {journal} {\bibinfo
  {journal} {Phys. Rev. A}\ }\textbf {\bibinfo {volume} {67}},\ \bibinfo
  {pages} {052301} (\bibinfo {year} {2003})}\BibitemShut {NoStop}%
\bibitem [{\citenamefont {Dubail}(2017)}]{dubail_entanglement_2017}%
  \BibitemOpen
  \bibfield  {author} {\bibinfo {author} {\bibfnamefont {J.}~\bibnamefont
  {Dubail}},\ }\bibfield  {title} {{\selectlanguage {en}\bibinfo {title}
  {Entanglement scaling of operators: a conformal field theory approach, with a
  glimpse of simulability of long-time dynamics in 1 + 1d}},\ }\href
  {https://doi.org/10.1088/1751-8121/aa6f38} {\bibfield  {journal} {\bibinfo
  {journal} {J. Phys. A: Math. Theor.}\ }\textbf {\bibinfo {volume} {50}},\
  \bibinfo {pages} {234001} (\bibinfo {year} {2017})}\BibitemShut {NoStop}%
\bibitem [{\citenamefont {Zhou}\ and\ \citenamefont
  {Luitz}(2017)}]{zhou_operator_2017}%
  \BibitemOpen
  \bibfield  {author} {\bibinfo {author} {\bibfnamefont {T.}~\bibnamefont
  {Zhou}}\ and\ \bibinfo {author} {\bibfnamefont {D.~J.}\ \bibnamefont
  {Luitz}},\ }\bibfield  {title} {\bibinfo {title} {Operator entanglement
  entropy of the time evolution operator in chaotic systems},\ }\href
  {https://doi.org/10.1103/PhysRevB.95.094206} {\bibfield  {journal} {\bibinfo
  {journal} {Phys. Rev. B}\ }\textbf {\bibinfo {volume} {95}},\ \bibinfo
  {pages} {094206} (\bibinfo {year} {2017})}\BibitemShut {NoStop}%
\bibitem [{\citenamefont {Zhang}\ \emph {et~al.}(2017)\citenamefont {Zhang},
  \citenamefont {Pollmann}, \citenamefont {Sondhi},\ and\ \citenamefont
  {Moessner}}]{zhang_density_2017}%
  \BibitemOpen
  \bibfield  {author} {\bibinfo {author} {\bibfnamefont {C.}~\bibnamefont
  {Zhang}}, \bibinfo {author} {\bibfnamefont {F.}~\bibnamefont {Pollmann}},
  \bibinfo {author} {\bibfnamefont {S.~L.}\ \bibnamefont {Sondhi}},\ and\
  \bibinfo {author} {\bibfnamefont {R.}~\bibnamefont {Moessner}},\ }\bibfield
  {title} {\bibinfo {title} {Density-matrix renormalization group study of
  many-body localization in {Floquet} eigenstates},\ }\href
  {https://doi.org/10.1002/andp.201600294} {\bibfield  {journal} {\bibinfo
  {journal} {Ann. Phys. (Berlin)}\ }\textbf {\bibinfo {volume} {529}},\
  \bibinfo {pages} {1600294} (\bibinfo {year} {2017})}\BibitemShut {NoStop}%
\bibitem [{\citenamefont {Pal}\ and\ \citenamefont
  {Lakshminarayan}(2018)}]{pal_entangling_2018}%
  \BibitemOpen
  \bibfield  {author} {\bibinfo {author} {\bibfnamefont {R.}~\bibnamefont
  {Pal}}\ and\ \bibinfo {author} {\bibfnamefont {A.}~\bibnamefont
  {Lakshminarayan}},\ }\bibfield  {title} {\bibinfo {title} {Entangling power
  of time-evolution operators in integrable and nonintegrable many-body
  systems},\ }\href {https://doi.org/10.1103/PhysRevB.98.174304} {\bibfield
  {journal} {\bibinfo  {journal} {Phys. Rev. B}\ }\textbf {\bibinfo {volume}
  {98}},\ \bibinfo {pages} {174304} (\bibinfo {year} {2018})}\BibitemShut
  {NoStop}%
\bibitem [{\citenamefont {Jonay}\ \emph {et~al.}(2018)\citenamefont {Jonay},
  \citenamefont {Huse},\ and\ \citenamefont
  {Nahum}}]{jonay_coarse-grained_2018}%
  \BibitemOpen
  \bibfield  {author} {\bibinfo {author} {\bibfnamefont {C.}~\bibnamefont
  {Jonay}}, \bibinfo {author} {\bibfnamefont {D.~A.}\ \bibnamefont {Huse}},\
  and\ \bibinfo {author} {\bibfnamefont {A.}~\bibnamefont {Nahum}},\
  }\href@noop {} {\bibinfo {title} {Coarse-grained dynamics of operator and
  state entanglement}} (\bibinfo {year} {2018}),\ \Eprint
  {https://arxiv.org/abs/1803.00089} {arXiv:1803.00089} \BibitemShut {NoStop}%
\bibitem [{\citenamefont {Lezama}\ and\ \citenamefont
  {Luitz}(2019)}]{lezama_power-law_2019}%
  \BibitemOpen
  \bibfield  {author} {\bibinfo {author} {\bibfnamefont {T.~L.~M.}\
  \bibnamefont {Lezama}}\ and\ \bibinfo {author} {\bibfnamefont {D.~J.}\
  \bibnamefont {Luitz}},\ }\bibfield  {title} {\bibinfo {title} {Power-law
  entanglement growth from typical product states},\ }\href
  {https://doi.org/10.1103/PhysRevResearch.1.033067} {\bibfield  {journal}
  {\bibinfo  {journal} {Phys. Rev. Res.}\ }\textbf {\bibinfo {volume} {1}},\
  \bibinfo {pages} {033067} (\bibinfo {year} {2019})}\BibitemShut {NoStop}%
\bibitem [{\citenamefont {Pain}\ and\ \citenamefont
  {Roy}(2024)}]{pain_entanglement_2024}%
  \BibitemOpen
  \bibfield  {author} {\bibinfo {author} {\bibfnamefont {B.}~\bibnamefont
  {Pain}}\ and\ \bibinfo {author} {\bibfnamefont {S.}~\bibnamefont {Roy}},\
  }\bibfield  {title} {\bibinfo {title} {Entanglement dynamics and eigenstate
  correlations in strongly disordered quantum many-body systems},\ }\href
  {https://doi.org/10.1103/PhysRevB.110.224201} {\bibfield  {journal} {\bibinfo
   {journal} {Phys. Rev. B}\ }\textbf {\bibinfo {volume} {110}},\ \bibinfo
  {pages} {224201} (\bibinfo {year} {2024})}\BibitemShut {NoStop}%
\bibitem [{\citenamefont {Thakur}\ \emph {et~al.}(2025)\citenamefont {Thakur},
  \citenamefont {Pain},\ and\ \citenamefont {Roy}}]{thakur_logarithmic_2025}%
  \BibitemOpen
  \bibfield  {author} {\bibinfo {author} {\bibfnamefont {R.}~\bibnamefont
  {Thakur}}, \bibinfo {author} {\bibfnamefont {B.}~\bibnamefont {Pain}},\ and\
  \bibinfo {author} {\bibfnamefont {S.}~\bibnamefont {Roy}},\ }\bibfield
  {title} {\bibinfo {title} {Logarithmic entanglement light cone from
  eigenstate correlations in the many-body localized phase},\ }\href
  {https://doi.org/10.1103/PhysRevB.111.174206} {\bibfield  {journal} {\bibinfo
   {journal} {Phys. Rev. B}\ }\textbf {\bibinfo {volume} {111}},\ \bibinfo
  {pages} {174206} (\bibinfo {year} {2025})}\BibitemShut {NoStop}%
\bibitem [{\citenamefont {Tonetto}\ and\ \citenamefont
  {Dubail}(2026)}]{tonetto_free_2026}%
  \BibitemOpen
  \bibfield  {author} {\bibinfo {author} {\bibfnamefont {F.}~\bibnamefont
  {Tonetto}}\ and\ \bibinfo {author} {\bibfnamefont {J.}~\bibnamefont
  {Dubail}},\ }\href@noop {} {\bibinfo {title} {Free fermion models with an
  operator entanglement growing as {$O(\sqrt{t})$}}} (\bibinfo {year} {2026}),\
  \Eprint {https://arxiv.org/abs/2610.05995} {arXiv:2610.05995} \BibitemShut
  {NoStop}%
\bibitem [{\citenamefont {Sala}\ \emph {et~al.}(2020)\citenamefont {Sala},
  \citenamefont {Rakovszky}, \citenamefont {Verresen}, \citenamefont {Knap},\
  and\ \citenamefont {Pollmann}}]{sala_ergodicity_2020}%
  \BibitemOpen
  \bibfield  {author} {\bibinfo {author} {\bibfnamefont {P.}~\bibnamefont
  {Sala}}, \bibinfo {author} {\bibfnamefont {T.}~\bibnamefont {Rakovszky}},
  \bibinfo {author} {\bibfnamefont {R.}~\bibnamefont {Verresen}}, \bibinfo
  {author} {\bibfnamefont {M.}~\bibnamefont {Knap}},\ and\ \bibinfo {author}
  {\bibfnamefont {F.}~\bibnamefont {Pollmann}},\ }\bibfield  {title} {\bibinfo
  {title} {Ergodicity {Breaking} {Arising} from {Hilbert} {Space}
  {Fragmentation} in {Dipole}-{Conserving} {Hamiltonians}},\ }\href
  {https://doi.org/10.1103/PhysRevX.10.011047} {\bibfield  {journal} {\bibinfo
  {journal} {Phys. Rev. X}\ }\textbf {\bibinfo {volume} {10}},\ \bibinfo
  {pages} {011047} (\bibinfo {year} {2020})}\BibitemShut {NoStop}%
\bibitem [{\citenamefont {Khemani}\ \emph {et~al.}(2020)\citenamefont
  {Khemani}, \citenamefont {Hermele},\ and\ \citenamefont
  {Nandkishore}}]{khemani_localization_2020}%
  \BibitemOpen
  \bibfield  {author} {\bibinfo {author} {\bibfnamefont {V.}~\bibnamefont
  {Khemani}}, \bibinfo {author} {\bibfnamefont {M.}~\bibnamefont {Hermele}},\
  and\ \bibinfo {author} {\bibfnamefont {R.}~\bibnamefont {Nandkishore}},\
  }\bibfield  {title} {\bibinfo {title} {Localization from {Hilbert} space
  shattering: {From} theory to physical realizations},\ }\href
  {https://doi.org/10.1103/PhysRevB.101.174204} {\bibfield  {journal} {\bibinfo
   {journal} {Phys. Rev. B}\ }\textbf {\bibinfo {volume} {101}},\ \bibinfo
  {pages} {174204} (\bibinfo {year} {2020})}\BibitemShut {NoStop}%
\bibitem [{\citenamefont {Moudgalya}\ \emph {et~al.}(2022)\citenamefont
  {Moudgalya}, \citenamefont {Bernevig},\ and\ \citenamefont
  {Regnault}}]{moudgalya_quantum_2022}%
  \BibitemOpen
  \bibfield  {author} {\bibinfo {author} {\bibfnamefont {S.}~\bibnamefont
  {Moudgalya}}, \bibinfo {author} {\bibfnamefont {B.~A.}\ \bibnamefont
  {Bernevig}},\ and\ \bibinfo {author} {\bibfnamefont {N.}~\bibnamefont
  {Regnault}},\ }\bibfield  {title} {{\selectlanguage {en}\bibinfo {title}
  {Quantum many-body scars and {Hilbert} space fragmentation: a review of exact
  results}},\ }\href {https://doi.org/10.1088/1361-6633/ac73a0} {\bibfield
  {journal} {\bibinfo  {journal} {Rep. Prog. Phys.}\ }\textbf {\bibinfo
  {volume} {85}},\ \bibinfo {pages} {086501} (\bibinfo {year}
  {2022})}\BibitemShut {NoStop}%
\bibitem [{\citenamefont {Wilkinson}\ \emph {et~al.}(2020)\citenamefont
  {Wilkinson}, \citenamefont {Klobas}, \citenamefont {Prosen},\ and\
  \citenamefont {Garrahan}}]{wilkinson_exact_2020}%
  \BibitemOpen
  \bibfield  {author} {\bibinfo {author} {\bibfnamefont {J.~W.~P.}\
  \bibnamefont {Wilkinson}}, \bibinfo {author} {\bibfnamefont {K.}~\bibnamefont
  {Klobas}}, \bibinfo {author} {\bibfnamefont {T.}~\bibnamefont {Prosen}},\
  and\ \bibinfo {author} {\bibfnamefont {J.~P.}\ \bibnamefont {Garrahan}},\
  }\bibfield  {title} {\bibinfo {title} {Exact solution of the {Floquet}-{PXP}
  cellular automaton},\ }\href {https://doi.org/10.1103/PhysRevE.102.062107}
  {\bibfield  {journal} {\bibinfo  {journal} {Phys. Rev. E}\ }\textbf {\bibinfo
  {volume} {102}},\ \bibinfo {pages} {062107} (\bibinfo {year}
  {2020})}\BibitemShut {NoStop}%
\bibitem [{\citenamefont {Zhao}\ \emph {et~al.}(2025)\citenamefont {Zhao},
  \citenamefont {Datla}, \citenamefont {Tian}, \citenamefont {Aliyu},\ and\
  \citenamefont {Loh}}]{zhao_observation_2025}%
  \BibitemOpen
  \bibfield  {author} {\bibinfo {author} {\bibfnamefont {L.}~\bibnamefont
  {Zhao}}, \bibinfo {author} {\bibfnamefont {P.~R.}\ \bibnamefont {Datla}},
  \bibinfo {author} {\bibfnamefont {W.}~\bibnamefont {Tian}}, \bibinfo {author}
  {\bibfnamefont {M.~M.}\ \bibnamefont {Aliyu}},\ and\ \bibinfo {author}
  {\bibfnamefont {H.}~\bibnamefont {Loh}},\ }\bibfield  {title} {\bibinfo
  {title} {Observation of {Quantum} {Thermalization} {Restricted} to {Hilbert}
  {Space} {Fragments} and $\mathbb{Z}_{2k}$ {Scars}},\ }\href
  {https://doi.org/10.1103/PhysRevX.15.011035} {\bibfield  {journal} {\bibinfo
  {journal} {Phys. Rev. X}\ }\textbf {\bibinfo {volume} {15}},\ \bibinfo
  {pages} {011035} (\bibinfo {year} {2025})}\BibitemShut {NoStop}%
\bibitem [{\citenamefont {Scherg}\ \emph {et~al.}(2021)\citenamefont {Scherg},
  \citenamefont {Kohlert}, \citenamefont {Sala}, \citenamefont {Pollmann},
  \citenamefont {Hebbe~Madhusudhana}, \citenamefont {Bloch},\ and\
  \citenamefont {Aidelsburger}}]{scherg_observing_2021}%
  \BibitemOpen
  \bibfield  {author} {\bibinfo {author} {\bibfnamefont {S.}~\bibnamefont
  {Scherg}}, \bibinfo {author} {\bibfnamefont {T.}~\bibnamefont {Kohlert}},
  \bibinfo {author} {\bibfnamefont {P.}~\bibnamefont {Sala}}, \bibinfo {author}
  {\bibfnamefont {F.}~\bibnamefont {Pollmann}}, \bibinfo {author}
  {\bibfnamefont {B.}~\bibnamefont {Hebbe~Madhusudhana}}, \bibinfo {author}
  {\bibfnamefont {I.}~\bibnamefont {Bloch}},\ and\ \bibinfo {author}
  {\bibfnamefont {M.}~\bibnamefont {Aidelsburger}},\ }\bibfield  {title}
  {{\selectlanguage {en}\bibinfo {title} {Observing non-ergodicity due to
  kinetic constraints in tilted {Fermi}-{Hubbard} chains}},\ }\href
  {https://doi.org/10.1038/s41467-021-24726-0} {\bibfield  {journal} {\bibinfo
  {journal} {Nat. Commun.}\ }\textbf {\bibinfo {volume} {12}},\ \bibinfo
  {pages} {4490} (\bibinfo {year} {2021})}\BibitemShut {NoStop}%
\bibitem [{\citenamefont {Adler}\ \emph {et~al.}(2024)\citenamefont {Adler},
  \citenamefont {Wei}, \citenamefont {Will}, \citenamefont {Srakaew},
  \citenamefont {Agrawal}, \citenamefont {Weckesser}, \citenamefont {Moessner},
  \citenamefont {Pollmann}, \citenamefont {Bloch},\ and\ \citenamefont
  {Zeiher}}]{adler_observation_2024}%
  \BibitemOpen
  \bibfield  {author} {\bibinfo {author} {\bibfnamefont {D.}~\bibnamefont
  {Adler}}, \bibinfo {author} {\bibfnamefont {D.}~\bibnamefont {Wei}}, \bibinfo
  {author} {\bibfnamefont {M.}~\bibnamefont {Will}}, \bibinfo {author}
  {\bibfnamefont {K.}~\bibnamefont {Srakaew}}, \bibinfo {author} {\bibfnamefont
  {S.}~\bibnamefont {Agrawal}}, \bibinfo {author} {\bibfnamefont
  {P.}~\bibnamefont {Weckesser}}, \bibinfo {author} {\bibfnamefont
  {R.}~\bibnamefont {Moessner}}, \bibinfo {author} {\bibfnamefont
  {F.}~\bibnamefont {Pollmann}}, \bibinfo {author} {\bibfnamefont
  {I.}~\bibnamefont {Bloch}},\ and\ \bibinfo {author} {\bibfnamefont
  {J.}~\bibnamefont {Zeiher}},\ }\bibfield  {title} {{\selectlanguage
  {en}\bibinfo {title} {Observation of {Hilbert} space fragmentation and
  fractonic excitations in {2D}}},\ }\href
  {https://doi.org/10.1038/s41586-024-08188-0} {\bibfield  {journal} {\bibinfo
  {journal} {Nature}\ }\textbf {\bibinfo {volume} {636}},\ \bibinfo {pages}
  {80} (\bibinfo {year} {2024})}\BibitemShut {NoStop}%
\bibitem [{\citenamefont {Hahn}\ \emph {et~al.}(2021)\citenamefont {Hahn},
  \citenamefont {McClarty},\ and\ \citenamefont
  {Luitz}}]{hahn_information_2021}%
  \BibitemOpen
  \bibfield  {author} {\bibinfo {author} {\bibfnamefont {D.}~\bibnamefont
  {Hahn}}, \bibinfo {author} {\bibfnamefont {P.~A.}\ \bibnamefont {McClarty}},\
  and\ \bibinfo {author} {\bibfnamefont {D.~J.}\ \bibnamefont {Luitz}},\
  }\bibfield  {title} {{\selectlanguage {en}\bibinfo {title} {Information
  dynamics in a model with {Hilbert} space fragmentation}},\ }\href
  {https://doi.org/10.21468/SciPostPhys.11.4.074} {\bibfield  {journal}
  {\bibinfo  {journal} {SciPost Phys.}\ }\textbf {\bibinfo {volume} {11}},\
  \bibinfo {pages} {074} (\bibinfo {year} {2021})}\BibitemShut {NoStop}%
\bibitem [{\citenamefont {Valencia-Tortora}\ \emph {et~al.}(2024)\citenamefont
  {Valencia-Tortora}, \citenamefont {Pancotti}, \citenamefont {Fleischhauer},
  \citenamefont {Bernien},\ and\ \citenamefont
  {Marino}}]{valencia-tortora_rydberg_2024}%
  \BibitemOpen
  \bibfield  {author} {\bibinfo {author} {\bibfnamefont {R.~J.}\ \bibnamefont
  {Valencia-Tortora}}, \bibinfo {author} {\bibfnamefont {N.}~\bibnamefont
  {Pancotti}}, \bibinfo {author} {\bibfnamefont {M.}~\bibnamefont
  {Fleischhauer}}, \bibinfo {author} {\bibfnamefont {H.}~\bibnamefont
  {Bernien}},\ and\ \bibinfo {author} {\bibfnamefont {J.}~\bibnamefont
  {Marino}},\ }\bibfield  {title} {\bibinfo {title} {Rydberg {Platform} for
  {Nonergodic} {Chiral} {Quantum} {Dynamics}},\ }\href
  {https://doi.org/10.1103/PhysRevLett.132.223201} {\bibfield  {journal}
  {\bibinfo  {journal} {Phys. Rev. Lett.}\ }\textbf {\bibinfo {volume} {132}},\
  \bibinfo {pages} {223201} (\bibinfo {year} {2024})}\BibitemShut {NoStop}%
\bibitem [{\citenamefont {Maity}\ and\ \citenamefont
  {Hamazaki}(2024)}]{maity2024kinetically}%
  \BibitemOpen
  \bibfield  {author} {\bibinfo {author} {\bibfnamefont {S.}~\bibnamefont
  {Maity}}\ and\ \bibinfo {author} {\bibfnamefont {R.}~\bibnamefont
  {Hamazaki}},\ }\bibfield  {title} {\bibinfo {title} {Kinetically constrained
  models constructed from dissipative quantum dynamics},\ }\href
  {https://doi.org/10.1103/PhysRevB.110.014301} {\bibfield  {journal} {\bibinfo
   {journal} {Phys. Rev. B}\ }\textbf {\bibinfo {volume} {110}},\ \bibinfo
  {pages} {014301} (\bibinfo {year} {2024})}\BibitemShut {NoStop}%
\bibitem [{\citenamefont {Chen}\ \emph {et~al.}(2026)\citenamefont {Chen},
  \citenamefont {Yan},\ and\ \citenamefont {Wu}}]{chen_area-law_2025}%
  \BibitemOpen
  \bibfield  {author} {\bibinfo {author} {\bibfnamefont {C.}~\bibnamefont
  {Chen}}, \bibinfo {author} {\bibfnamefont {S.}~\bibnamefont {Yan}},\ and\
  \bibinfo {author} {\bibfnamefont {B.}~\bibnamefont {Wu}},\ }\bibfield
  {title} {\bibinfo {title} {Area-law entanglement in quantum chaotic
  systems},\ }\href {https://doi.org/10.1103/m9sq-j42t} {\bibfield  {journal}
  {\bibinfo  {journal} {Phys. Rev. E}\ }\textbf {\bibinfo {volume} {114}},\
  \bibinfo {pages} {034203} (\bibinfo {year} {2026})}\BibitemShut {NoStop}%
\bibitem [{\citenamefont {White}\ \emph {et~al.}(2026)\citenamefont {White},
  \citenamefont {Ramesh}, \citenamefont {Impertro}, \citenamefont {Anand},
  \citenamefont {Cesa}, \citenamefont {Giudici}, \citenamefont {Iadecola},
  \citenamefont {Pichler},\ and\ \citenamefont {Bernien}}]{white_quantum_2026}%
  \BibitemOpen
  \bibfield  {author} {\bibinfo {author} {\bibfnamefont {R.}~\bibnamefont
  {White}}, \bibinfo {author} {\bibfnamefont {V.}~\bibnamefont {Ramesh}},
  \bibinfo {author} {\bibfnamefont {A.}~\bibnamefont {Impertro}}, \bibinfo
  {author} {\bibfnamefont {S.}~\bibnamefont {Anand}}, \bibinfo {author}
  {\bibfnamefont {F.}~\bibnamefont {Cesa}}, \bibinfo {author} {\bibfnamefont
  {G.}~\bibnamefont {Giudici}}, \bibinfo {author} {\bibfnamefont
  {T.}~\bibnamefont {Iadecola}}, \bibinfo {author} {\bibfnamefont
  {H.}~\bibnamefont {Pichler}},\ and\ \bibinfo {author} {\bibfnamefont
  {H.}~\bibnamefont {Bernien}},\ }\href@noop {} {\bibinfo {title} {Quantum
  {Cellular} {Automata} on a {Dual}-{Species} {Rydberg} {Processor}}} (\bibinfo
  {year} {2026}),\ \Eprint {https://arxiv.org/abs/2601.16257}
  {arXiv:2601.16257} \BibitemShut {NoStop}%
\bibitem [{\citenamefont {Jones}\ \emph {et~al.}(2022)\citenamefont {Jones},
  \citenamefont {Hillberry}, \citenamefont {Jones}, \citenamefont {Fasihi},
  \citenamefont {Roushan}, \citenamefont {Jiang}, \citenamefont {Ho},
  \citenamefont {Neill}, \citenamefont {Ostby}, \citenamefont {Graf},
  \citenamefont {Kapit},\ and\ \citenamefont {Carr}}]{jones_small-world_2022}%
  \BibitemOpen
  \bibfield  {author} {\bibinfo {author} {\bibfnamefont {E.~B.}\ \bibnamefont
  {Jones}}, \bibinfo {author} {\bibfnamefont {L.~E.}\ \bibnamefont
  {Hillberry}}, \bibinfo {author} {\bibfnamefont {M.~T.}\ \bibnamefont
  {Jones}}, \bibinfo {author} {\bibfnamefont {M.}~\bibnamefont {Fasihi}},
  \bibinfo {author} {\bibfnamefont {P.}~\bibnamefont {Roushan}}, \bibinfo
  {author} {\bibfnamefont {Z.}~\bibnamefont {Jiang}}, \bibinfo {author}
  {\bibfnamefont {A.}~\bibnamefont {Ho}}, \bibinfo {author} {\bibfnamefont
  {C.}~\bibnamefont {Neill}}, \bibinfo {author} {\bibfnamefont
  {E.}~\bibnamefont {Ostby}}, \bibinfo {author} {\bibfnamefont
  {P.}~\bibnamefont {Graf}}, \bibinfo {author} {\bibfnamefont {E.}~\bibnamefont
  {Kapit}},\ and\ \bibinfo {author} {\bibfnamefont {L.~D.}\ \bibnamefont
  {Carr}},\ }\bibfield  {title} {{\selectlanguage {en}\bibinfo {title}
  {Small-world complex network generation on a digital quantum processor}},\
  }\href {https://doi.org/10.1038/s41467-022-32056-y} {\bibfield  {journal}
  {\bibinfo  {journal} {Nat. Commun.}\ }\textbf {\bibinfo {volume} {13}},\
  \bibinfo {pages} {4483} (\bibinfo {year} {2022})}\BibitemShut {NoStop}%
\bibitem [{\citenamefont {Moudgalya}\ and\ \citenamefont
  {Motrunich}(2022)}]{moudgalya_hilbert_2022}%
  \BibitemOpen
  \bibfield  {author} {\bibinfo {author} {\bibfnamefont {S.}~\bibnamefont
  {Moudgalya}}\ and\ \bibinfo {author} {\bibfnamefont {O.~I.}\ \bibnamefont
  {Motrunich}},\ }\bibfield  {title} {\bibinfo {title} {Hilbert {Space}
  {Fragmentation} and {Commutant} {Algebras}},\ }\href
  {https://doi.org/10.1103/PhysRevX.12.011050} {\bibfield  {journal} {\bibinfo
  {journal} {Phys. Rev. X}\ }\textbf {\bibinfo {volume} {12}},\ \bibinfo
  {pages} {011050} (\bibinfo {year} {2022})}\BibitemShut {NoStop}%
\bibitem [{\citenamefont {Hillberry}\ \emph {et~al.}(2021)\citenamefont
  {Hillberry}, \citenamefont {Jones}, \citenamefont {Vargas}, \citenamefont
  {Rall}, \citenamefont {Yunger~Halpern}, \citenamefont {Bao}, \citenamefont
  {Notarnicola}, \citenamefont {Montangero},\ and\ \citenamefont
  {Carr}}]{hillberry_entangled_2021}%
  \BibitemOpen
  \bibfield  {author} {\bibinfo {author} {\bibfnamefont {L.~E.}\ \bibnamefont
  {Hillberry}}, \bibinfo {author} {\bibfnamefont {M.~T.}\ \bibnamefont
  {Jones}}, \bibinfo {author} {\bibfnamefont {D.~L.}\ \bibnamefont {Vargas}},
  \bibinfo {author} {\bibfnamefont {P.}~\bibnamefont {Rall}}, \bibinfo {author}
  {\bibfnamefont {N.}~\bibnamefont {Yunger~Halpern}}, \bibinfo {author}
  {\bibfnamefont {N.}~\bibnamefont {Bao}}, \bibinfo {author} {\bibfnamefont
  {S.}~\bibnamefont {Notarnicola}}, \bibinfo {author} {\bibfnamefont
  {S.}~\bibnamefont {Montangero}},\ and\ \bibinfo {author} {\bibfnamefont
  {L.~D.}\ \bibnamefont {Carr}},\ }\bibfield  {title} {{\selectlanguage
  {en}\bibinfo {title} {Entangled quantum cellular automata, physical
  complexity, and {Goldilocks} rules}},\ }\href
  {https://doi.org/10.1088/2058-9565/ac1c41} {\bibfield  {journal} {\bibinfo
  {journal} {Quantum Sci. Technol.}\ }\textbf {\bibinfo {volume} {6}},\
  \bibinfo {pages} {045017} (\bibinfo {year} {2021})}\BibitemShut {NoStop}%
\bibitem [{\citenamefont {Ney}\ \emph {et~al.}(2022)\citenamefont {Ney},
  \citenamefont {Notarnicola}, \citenamefont {Montangero},\ and\ \citenamefont
  {Morigi}}]{ney_entanglement_2022}%
  \BibitemOpen
  \bibfield  {author} {\bibinfo {author} {\bibfnamefont {P.-M.}\ \bibnamefont
  {Ney}}, \bibinfo {author} {\bibfnamefont {S.}~\bibnamefont {Notarnicola}},
  \bibinfo {author} {\bibfnamefont {S.}~\bibnamefont {Montangero}},\ and\
  \bibinfo {author} {\bibfnamefont {G.}~\bibnamefont {Morigi}},\ }\bibfield
  {title} {\bibinfo {title} {Entanglement in the quantum {Game} of {Life}},\
  }\href {https://doi.org/10.1103/PhysRevA.105.012416} {\bibfield  {journal}
  {\bibinfo  {journal} {Phys. Rev. A}\ }\textbf {\bibinfo {volume} {105}},\
  \bibinfo {pages} {012416} (\bibinfo {year} {2022})}\BibitemShut {NoStop}%
\bibitem [{\citenamefont {Farrelly}(2020)}]{farrelly_review_2020}%
  \BibitemOpen
  \bibfield  {author} {\bibinfo {author} {\bibfnamefont {T.}~\bibnamefont
  {Farrelly}},\ }\bibfield  {title} {\bibinfo {title} {A review of {Quantum}
  {Cellular} {Automata}},\ }\href {https://doi.org/10.22331/q-2020-11-30-368}
  {\bibfield  {journal} {\bibinfo  {journal} {Quantum}\ }\textbf {\bibinfo
  {volume} {4}},\ \bibinfo {pages} {368} (\bibinfo {year} {2020})}\BibitemShut
  {NoStop}%
\bibitem [{\citenamefont {Piroli}\ and\ \citenamefont
  {Cirac}(2020)}]{piroli_quantum_2020}%
  \BibitemOpen
  \bibfield  {author} {\bibinfo {author} {\bibfnamefont {L.}~\bibnamefont
  {Piroli}}\ and\ \bibinfo {author} {\bibfnamefont {J.~I.}\ \bibnamefont
  {Cirac}},\ }\bibfield  {title} {\bibinfo {title} {Quantum {Cellular}
  {Automata}, {Tensor} {Networks}, and {Area} {Laws}},\ }\href
  {https://doi.org/10.1103/PhysRevLett.125.190402} {\bibfield  {journal}
  {\bibinfo  {journal} {Phys. Rev. Lett.}\ }\textbf {\bibinfo {volume} {125}},\
  \bibinfo {pages} {190402} (\bibinfo {year} {2020})}\BibitemShut {NoStop}%
\bibitem [{\citenamefont {Wolfram}(1983)}]{wolfram1983statistical}%
  \BibitemOpen
  \bibfield  {author} {\bibinfo {author} {\bibfnamefont {S.}~\bibnamefont
  {Wolfram}},\ }\bibfield  {title} {\bibinfo {title} {Statistical mechanics of
  cellular automata},\ }\href {https://doi.org/10.1103/RevModPhys.55.601}
  {\bibfield  {journal} {\bibinfo  {journal} {Rev. Mod. Phys.}\ }\textbf
  {\bibinfo {volume} {55}},\ \bibinfo {pages} {601} (\bibinfo {year}
  {1983})}\BibitemShut {NoStop}%
\bibitem [{\citenamefont {Wintermantel}\ \emph {et~al.}(2020)\citenamefont
  {Wintermantel}, \citenamefont {Wang}, \citenamefont {Lochead}, \citenamefont
  {Shevate}, \citenamefont {Brennen},\ and\ \citenamefont
  {Whitlock}}]{wintermantel_unitary_2020}%
  \BibitemOpen
  \bibfield  {author} {\bibinfo {author} {\bibfnamefont {T.~M.}\ \bibnamefont
  {Wintermantel}}, \bibinfo {author} {\bibfnamefont {Y.}~\bibnamefont {Wang}},
  \bibinfo {author} {\bibfnamefont {G.}~\bibnamefont {Lochead}}, \bibinfo
  {author} {\bibfnamefont {S.}~\bibnamefont {Shevate}}, \bibinfo {author}
  {\bibfnamefont {G.~K.}\ \bibnamefont {Brennen}},\ and\ \bibinfo {author}
  {\bibfnamefont {S.}~\bibnamefont {Whitlock}},\ }\bibfield  {title} {\bibinfo
  {title} {Unitary and {Nonunitary} {Quantum} {Cellular} {Automata} with
  {Rydberg} {Arrays}},\ }\href {https://doi.org/10.1103/PhysRevLett.124.070503}
  {\bibfield  {journal} {\bibinfo  {journal} {Phys. Rev. Lett.}\ }\textbf
  {\bibinfo {volume} {124}},\ \bibinfo {pages} {070503} (\bibinfo {year}
  {2020})}\BibitemShut {NoStop}%
\bibitem [{\citenamefont {Huerta~Alderete}\ \emph {et~al.}(2020)\citenamefont
  {Huerta~Alderete}, \citenamefont {Singh}, \citenamefont {Nguyen},
  \citenamefont {Zhu}, \citenamefont {Balu}, \citenamefont {Monroe},
  \citenamefont {Chandrashekar},\ and\ \citenamefont
  {Linke}}]{huerta_alderete_quantum_2020}%
  \BibitemOpen
  \bibfield  {author} {\bibinfo {author} {\bibfnamefont {C.}~\bibnamefont
  {Huerta~Alderete}}, \bibinfo {author} {\bibfnamefont {S.}~\bibnamefont
  {Singh}}, \bibinfo {author} {\bibfnamefont {N.~H.}\ \bibnamefont {Nguyen}},
  \bibinfo {author} {\bibfnamefont {D.}~\bibnamefont {Zhu}}, \bibinfo {author}
  {\bibfnamefont {R.}~\bibnamefont {Balu}}, \bibinfo {author} {\bibfnamefont
  {C.}~\bibnamefont {Monroe}}, \bibinfo {author} {\bibfnamefont {C.~M.}\
  \bibnamefont {Chandrashekar}},\ and\ \bibinfo {author} {\bibfnamefont
  {N.~M.}\ \bibnamefont {Linke}},\ }\bibfield  {title} {{\selectlanguage
  {en}\bibinfo {title} {Quantum walks and {Dirac} cellular automata on a
  programmable trapped-ion quantum computer}},\ }\href
  {https://doi.org/10.1038/s41467-020-17519-4} {\bibfield  {journal} {\bibinfo
  {journal} {Nat. Commun.}\ }\textbf {\bibinfo {volume} {11}},\ \bibinfo
  {pages} {3720} (\bibinfo {year} {2020})}\BibitemShut {NoStop}%
\bibitem [{\citenamefont {Suprano}\ \emph {et~al.}(2024)\citenamefont
  {Suprano}, \citenamefont {Zia}, \citenamefont {Polino}, \citenamefont
  {Poderini}, \citenamefont {Carvacho}, \citenamefont {Sciarrino},
  \citenamefont {Lugli}, \citenamefont {Bisio},\ and\ \citenamefont
  {Perinotti}}]{suprano_photonic_2024}%
  \BibitemOpen
  \bibfield  {author} {\bibinfo {author} {\bibfnamefont {A.}~\bibnamefont
  {Suprano}}, \bibinfo {author} {\bibfnamefont {D.}~\bibnamefont {Zia}},
  \bibinfo {author} {\bibfnamefont {E.}~\bibnamefont {Polino}}, \bibinfo
  {author} {\bibfnamefont {D.}~\bibnamefont {Poderini}}, \bibinfo {author}
  {\bibfnamefont {G.}~\bibnamefont {Carvacho}}, \bibinfo {author}
  {\bibfnamefont {F.}~\bibnamefont {Sciarrino}}, \bibinfo {author}
  {\bibfnamefont {M.}~\bibnamefont {Lugli}}, \bibinfo {author} {\bibfnamefont
  {A.}~\bibnamefont {Bisio}},\ and\ \bibinfo {author} {\bibfnamefont
  {P.}~\bibnamefont {Perinotti}},\ }\bibfield  {title} {\bibinfo {title}
  {Photonic cellular automaton simulation of relativistic quantum fields:
  {Observation} of {Zitterbewegung}},\ }\href
  {https://doi.org/10.1103/PhysRevResearch.6.033136} {\bibfield  {journal}
  {\bibinfo  {journal} {Phys. Rev. Res.}\ }\textbf {\bibinfo {volume} {6}},\
  \bibinfo {pages} {033136} (\bibinfo {year} {2024})}\BibitemShut {NoStop}%
\bibitem [{\citenamefont {Bernien}\ \emph {et~al.}(2017)\citenamefont
  {Bernien}, \citenamefont {Schwartz}, \citenamefont {Keesling}, \citenamefont
  {Levine}, \citenamefont {Omran}, \citenamefont {Pichler}, \citenamefont
  {Choi}, \citenamefont {Zibrov}, \citenamefont {Endres}, \citenamefont
  {Greiner}, \citenamefont {Vuletić},\ and\ \citenamefont
  {Lukin}}]{bernien_probing_2017}%
  \BibitemOpen
  \bibfield  {author} {\bibinfo {author} {\bibfnamefont {H.}~\bibnamefont
  {Bernien}}, \bibinfo {author} {\bibfnamefont {S.}~\bibnamefont {Schwartz}},
  \bibinfo {author} {\bibfnamefont {A.}~\bibnamefont {Keesling}}, \bibinfo
  {author} {\bibfnamefont {H.}~\bibnamefont {Levine}}, \bibinfo {author}
  {\bibfnamefont {A.}~\bibnamefont {Omran}}, \bibinfo {author} {\bibfnamefont
  {H.}~\bibnamefont {Pichler}}, \bibinfo {author} {\bibfnamefont
  {S.}~\bibnamefont {Choi}}, \bibinfo {author} {\bibfnamefont {A.~S.}\
  \bibnamefont {Zibrov}}, \bibinfo {author} {\bibfnamefont {M.}~\bibnamefont
  {Endres}}, \bibinfo {author} {\bibfnamefont {M.}~\bibnamefont {Greiner}},
  \bibinfo {author} {\bibfnamefont {V.}~\bibnamefont {Vuletić}},\ and\
  \bibinfo {author} {\bibfnamefont {M.~D.}\ \bibnamefont {Lukin}},\ }\bibfield
  {title} {{\selectlanguage {en}\bibinfo {title} {Probing many-body dynamics on
  a 51-atom quantum simulator}},\ }\href {https://doi.org/10.1038/nature24622}
  {\bibfield  {journal} {\bibinfo  {journal} {Nature}\ }\textbf {\bibinfo
  {volume} {551}},\ \bibinfo {pages} {579} (\bibinfo {year}
  {2017})}\BibitemShut {NoStop}%
\bibitem [{\citenamefont {Turner}\ \emph {et~al.}(2018)\citenamefont {Turner},
  \citenamefont {Michailidis}, \citenamefont {Abanin}, \citenamefont {Serbyn},\
  and\ \citenamefont {Papić}}]{turner_weak_2018}%
  \BibitemOpen
  \bibfield  {author} {\bibinfo {author} {\bibfnamefont {C.~J.}\ \bibnamefont
  {Turner}}, \bibinfo {author} {\bibfnamefont {A.~A.}\ \bibnamefont
  {Michailidis}}, \bibinfo {author} {\bibfnamefont {D.~A.}\ \bibnamefont
  {Abanin}}, \bibinfo {author} {\bibfnamefont {M.}~\bibnamefont {Serbyn}},\
  and\ \bibinfo {author} {\bibfnamefont {Z.}~\bibnamefont {Papić}},\
  }\bibfield  {title} {{\selectlanguage {en}\bibinfo {title} {Weak ergodicity
  breaking from quantum many-body scars}},\ }\href
  {https://doi.org/10.1038/s41567-018-0137-5} {\bibfield  {journal} {\bibinfo
  {journal} {Nat. Phys.}\ }\textbf {\bibinfo {volume} {14}},\ \bibinfo {pages}
  {745} (\bibinfo {year} {2018})}\BibitemShut {NoStop}%
\bibitem [{\citenamefont {Inokuchi}(1998)}]{inokuchi_behaviors_1998}%
  \BibitemOpen
  \bibfield  {author} {\bibinfo {author} {\bibfnamefont {S.}~\bibnamefont
  {Inokuchi}},\ }\bibfield  {title} {{\selectlanguage {en}\bibinfo {title} {On
  behaviors of cellular automata with rule 156}},\ }\href
  {https://doi.org/10.5109/13474} {\bibfield  {journal} {\bibinfo  {journal}
  {Bull. Inform. Cybern.}\ }\textbf {\bibinfo {volume} {30}},\ \bibinfo {pages}
  {121} (\bibinfo {year} {1998})}\BibitemShut {NoStop}%
\bibitem [{\citenamefont {Bakker}\ and\ \citenamefont
  {Merbis}(2024)}]{merbis_operator_2024}%
  \BibitemOpen
  \bibfield  {author} {\bibinfo {author} {\bibfnamefont {C.}~\bibnamefont
  {Bakker}}\ and\ \bibinfo {author} {\bibfnamefont {W.}~\bibnamefont
  {Merbis}},\ }\bibfield  {title} {\bibinfo {title} {Operator entanglement
  growth quantifies complexity of cellular automata},\ }in\ \href
  {https://doi.org/10.1007/978-3-031-63749-0_3} {\emph {\bibinfo {booktitle}
  {Computational Science -- ICCS 2024, Part I}}},\ \bibinfo {editor} {edited
  by\ \bibinfo {editor} {\bibfnamefont {L.}~\bibnamefont {Franco}}, \bibinfo
  {editor} {\bibfnamefont {C.}~\bibnamefont {de~Mulatier}}, \bibinfo {editor}
  {\bibfnamefont {M.}~\bibnamefont {Paszynski}}, \bibinfo {editor}
  {\bibfnamefont {V.~V.}\ \bibnamefont {Krzhizhanovskaya}}, \bibinfo {editor}
  {\bibfnamefont {J.~J.}\ \bibnamefont {Dongarra}},\ and\ \bibinfo {editor}
  {\bibfnamefont {P.~M.~A.}\ \bibnamefont {Sloot}}}\ (\bibinfo  {publisher}
  {Springer},\ \bibinfo {address} {Cham},\ \bibinfo {year} {2024})\ pp.\
  \bibinfo {pages} {33--47}\BibitemShut {NoStop}%
\bibitem [{\citenamefont {Fukś}(2025)}]{fuks_solving_2025}%
  \BibitemOpen
  \bibfield  {author} {\bibinfo {author} {\bibfnamefont {H.}~\bibnamefont
  {Fukś}},\ }\bibfield  {title} {\bibinfo {title} {Solving the initial value
  problem for cellular automata by pattern decomposition},\ }in\ \href
  {https://doi.org/10.1007/978-3-031-78757-7_1} {\emph {\bibinfo {booktitle}
  {Advances in Cellular Automata, Volume 1: Theory}}},\ \bibinfo {editor}
  {edited by\ \bibinfo {editor} {\bibfnamefont {A.}~\bibnamefont {Adamatzky}},
  \bibinfo {editor} {\bibfnamefont {G.~C.}\ \bibnamefont {Sirakoulis}},\ and\
  \bibinfo {editor} {\bibfnamefont {G.~J.}\ \bibnamefont {Martinez}}}\
  (\bibinfo  {publisher} {Springer},\ \bibinfo {address} {Cham},\ \bibinfo
  {year} {2025})\ pp.\ \bibinfo {pages} {1--27}\BibitemShut {NoStop}%
\bibitem [{SM()}]{SM}%
  \BibitemOpen
  \href@noop {} {}\bibinfo {note} {See Supplemental Material}\BibitemShut
  {NoStop}%
\bibitem [{\citenamefont {Prosen}\ and\ \citenamefont
  {Pižorn}(2007)}]{prosen_operator_2007}%
  \BibitemOpen
  \bibfield  {author} {\bibinfo {author} {\bibfnamefont {T.}~\bibnamefont
  {Prosen}}\ and\ \bibinfo {author} {\bibfnamefont {I.}~\bibnamefont
  {Pižorn}},\ }\bibfield  {title} {\bibinfo {title} {Operator space
  entanglement entropy in a transverse {Ising} chain},\ }\href
  {https://doi.org/10.1103/PhysRevA.76.032316} {\bibfield  {journal} {\bibinfo
  {journal} {Phys. Rev. A}\ }\textbf {\bibinfo {volume} {76}},\ \bibinfo
  {pages} {032316} (\bibinfo {year} {2007})}\BibitemShut {NoStop}%
\bibitem [{\citenamefont {Alba}\ \emph {et~al.}(2019)\citenamefont {Alba},
  \citenamefont {Dubail},\ and\ \citenamefont {Medenjak}}]{alba_operator_2019}%
  \BibitemOpen
  \bibfield  {author} {\bibinfo {author} {\bibfnamefont {V.}~\bibnamefont
  {Alba}}, \bibinfo {author} {\bibfnamefont {J.}~\bibnamefont {Dubail}},\ and\
  \bibinfo {author} {\bibfnamefont {M.}~\bibnamefont {Medenjak}},\ }\bibfield
  {title} {\bibinfo {title} {Operator {Entanglement} in {Interacting}
  {Integrable} {Quantum} {Systems}: {The} {Case} of the {Rule} 54 {Chain}},\
  }\href {https://doi.org/10.1103/PhysRevLett.122.250603} {\bibfield  {journal}
  {\bibinfo  {journal} {Phys. Rev. Lett.}\ }\textbf {\bibinfo {volume} {122}},\
  \bibinfo {pages} {250603} (\bibinfo {year} {2019})}\BibitemShut {NoStop}%
\bibitem [{\citenamefont {Tan}\ and\ \citenamefont
  {Prosen}(2026)}]{tan2026logarithmic}%
  \BibitemOpen
  \bibfield  {author} {\bibinfo {author} {\bibfnamefont {M.~T.}\ \bibnamefont
  {Tan}}\ and\ \bibinfo {author} {\bibfnamefont {T.}~\bibnamefont {Prosen}},\
  }\bibfield  {title} {\bibinfo {title} {Logarithmic growth of operator
  entanglement in a clean nonintegrable circuit},\ }\href
  {https://doi.org/10.1103/sqyj-5spd} {\bibfield  {journal} {\bibinfo
  {journal} {Phys. Rev. B}\ }\textbf {\bibinfo {volume} {113}},\ \bibinfo
  {pages} {224316} (\bibinfo {year} {2026})}\BibitemShut {NoStop}%
\bibitem [{\citenamefont {Pozsgay}(2026)}]{pozsgay2026growth}%
  \BibitemOpen
  \bibfield  {author} {\bibinfo {author} {\bibfnamefont {B.}~\bibnamefont
  {Pozsgay}},\ }\href@noop {} {\bibinfo {title} {On the growth of operator
  entanglement in brickwork circuits with {Yang}--{Baxter} gates}} (\bibinfo
  {year} {2026}),\ \Eprint {https://arxiv.org/abs/2609.05121}
  {arXiv:2609.05121} \BibitemShut {NoStop}%
\bibitem [{\citenamefont {Kovács}\ \emph {et~al.}(2026)\citenamefont
  {Kovács}, \citenamefont {Turner},\ and\ \citenamefont
  {Masanes}}]{kovacs2026causally}%
  \BibitemOpen
  \bibfield  {author} {\bibinfo {author} {\bibfnamefont {M.~D.}\ \bibnamefont
  {Kovács}}, \bibinfo {author} {\bibfnamefont {C.~J.}\ \bibnamefont
  {Turner}},\ and\ \bibinfo {author} {\bibfnamefont {L.}~\bibnamefont
  {Masanes}},\ }\href@noop {} {\bibinfo {title} {Causally constrained quantum
  operator dynamics}} (\bibinfo {year} {2026}),\ \Eprint
  {https://arxiv.org/abs/2602.06913} {arXiv:2602.06913} \BibitemShut {NoStop}%
\bibitem [{\citenamefont {Patel}\ \emph {et~al.}(2005)\citenamefont {Patel},
  \citenamefont {Raghunathan},\ and\ \citenamefont
  {Rungta}}]{patel2005quantum}%
  \BibitemOpen
  \bibfield  {author} {\bibinfo {author} {\bibfnamefont {A.}~\bibnamefont
  {Patel}}, \bibinfo {author} {\bibfnamefont {K.~S.}\ \bibnamefont
  {Raghunathan}},\ and\ \bibinfo {author} {\bibfnamefont {P.}~\bibnamefont
  {Rungta}},\ }\bibfield  {title} {\bibinfo {title} {Quantum random walks do
  not need a coin toss},\ }\href {https://doi.org/10.1103/PhysRevA.71.032347}
  {\bibfield  {journal} {\bibinfo  {journal} {Phys. Rev. A}\ }\textbf {\bibinfo
  {volume} {71}},\ \bibinfo {pages} {032347} (\bibinfo {year}
  {2005})}\BibitemShut {NoStop}%
\bibitem [{\citenamefont {Mazur}(1969)}]{mazur_non-ergodicity_1969}%
  \BibitemOpen
  \bibfield  {author} {\bibinfo {author} {\bibfnamefont {P.}~\bibnamefont
  {Mazur}},\ }\bibfield  {title} {\bibinfo {title} {Non-ergodicity of phase
  functions in certain systems},\ }\href
  {https://doi.org/10.1016/0031-8914(69)90185-2} {\bibfield  {journal}
  {\bibinfo  {journal} {Physica (Utrecht)}\ }\textbf {\bibinfo {volume} {43}},\
  \bibinfo {pages} {533} (\bibinfo {year} {1969})}\BibitemShut {NoStop}%
\bibitem [{\citenamefont {Suzuki}(1971)}]{suzuki_ergodicity_1971}%
  \BibitemOpen
  \bibfield  {author} {\bibinfo {author} {\bibfnamefont {M.}~\bibnamefont
  {Suzuki}},\ }\bibfield  {title} {\bibinfo {title} {Ergodicity, constants of
  motion, and bounds for susceptibilities},\ }\href
  {https://doi.org/10.1016/0031-8914(71)90226-6} {\bibfield  {journal}
  {\bibinfo  {journal} {Physica (Utrecht)}\ }\textbf {\bibinfo {volume} {51}},\
  \bibinfo {pages} {277} (\bibinfo {year} {1971})}\BibitemShut {NoStop}%
\bibitem [{\citenamefont {Li}\ \emph {et~al.}(2023)\citenamefont {Li},
  \citenamefont {Sala},\ and\ \citenamefont {Pollmann}}]{li2023hilbert}%
  \BibitemOpen
  \bibfield  {author} {\bibinfo {author} {\bibfnamefont {Y.}~\bibnamefont
  {Li}}, \bibinfo {author} {\bibfnamefont {P.}~\bibnamefont {Sala}},\ and\
  \bibinfo {author} {\bibfnamefont {F.}~\bibnamefont {Pollmann}},\ }\bibfield
  {title} {\bibinfo {title} {Hilbert space fragmentation in open quantum
  systems},\ }\href {https://doi.org/10.1103/PhysRevResearch.5.043239}
  {\bibfield  {journal} {\bibinfo  {journal} {Phys. Rev. Res.}\ }\textbf
  {\bibinfo {volume} {5}},\ \bibinfo {pages} {043239} (\bibinfo {year}
  {2023})}\BibitemShut {NoStop}%
\bibitem [{\citenamefont {Zhou}\ \emph {et~al.}(2026)\citenamefont {Zhou},
  \citenamefont {Yang},\ and\ \citenamefont {Chen}}]{zhou_quantum_2026}%
  \BibitemOpen
  \bibfield  {author} {\bibinfo {author} {\bibfnamefont {Z.}~\bibnamefont
  {Zhou}}, \bibinfo {author} {\bibfnamefont {T.-H.}\ \bibnamefont {Yang}},\
  and\ \bibinfo {author} {\bibfnamefont {B.-T.}\ \bibnamefont {Chen}},\
  }\href@noop {} {\bibinfo {title} {Quantum {Hilbert} {Space} {Fragmentation}
  and {Entangled} {Frozen} {States}}} (\bibinfo {year} {2026}),\ \Eprint
  {https://arxiv.org/abs/2604.05218} {arXiv:2604.05218} \BibitemShut {NoStop}%
\bibitem [{\citenamefont {Han}\ \emph {et~al.}(2026)\citenamefont {Han},
  \citenamefont {Hart}, \citenamefont {Khudorozhkov},\ and\ \citenamefont
  {Nandkishore}}]{han_quantum_2026}%
  \BibitemOpen
  \bibfield  {author} {\bibinfo {author} {\bibfnamefont {Y.}~\bibnamefont
  {Han}}, \bibinfo {author} {\bibfnamefont {O.}~\bibnamefont {Hart}}, \bibinfo
  {author} {\bibfnamefont {A.}~\bibnamefont {Khudorozhkov}},\ and\ \bibinfo
  {author} {\bibfnamefont {R.}~\bibnamefont {Nandkishore}},\ }\href@noop {}
  {\bibinfo {title} {Quantum {Fragmentation}}} (\bibinfo {year} {2026}),\
  \Eprint {https://arxiv.org/abs/2604.06461} {arXiv:2604.06461} \BibitemShut
  {NoStop}%
\end{thebibliography}%


\begin{thebibliography}{27}%
\makeatletter
\providecommand \@ifxundefined [1]{%
 \@ifx{#1\undefined}
}%
\providecommand \@ifnum [1]{%
 \ifnum #1\expandafter \@firstoftwo
 \else \expandafter \@secondoftwo
 \fi
}%
\providecommand \@ifx [1]{%
 \ifx #1\expandafter \@firstoftwo
 \else \expandafter \@secondoftwo
 \fi
}%
\providecommand \natexlab [1]{#1}%
\providecommand \enquote  [1]{``#1''}%
\providecommand \bibnamefont  [1]{#1}%
\providecommand \bibfnamefont [1]{#1}%
\providecommand \citenamefont [1]{#1}%
\providecommand \href@noop [0]{\@secondoftwo}%
\providecommand \href [0]{\begingroup \@sanitize@url \@href}%
\providecommand \@href[1]{\@@startlink{#1}\@@href}%
\providecommand \@@href[1]{\endgroup#1\@@endlink}%
\providecommand \@sanitize@url [0]{\catcode `\\12\catcode `\$12\catcode
  `\&12\catcode `\#12\catcode `\^12\catcode `\_12\catcode `\%12\relax}%
\providecommand \@@startlink[1]{}%
\providecommand \@@endlink[0]{}%
\providecommand \url  [0]{\begingroup\@sanitize@url \@url }%
\providecommand \@url [1]{\endgroup\@href {#1}{\urlprefix }}%
\providecommand \urlprefix  [0]{URL }%
\providecommand \Eprint [0]{\href }%
\providecommand \doibase [0]{https://doi.org/}%
\providecommand \selectlanguage [0]{\@gobble}%
\providecommand \bibinfo  [0]{\@secondoftwo}%
\providecommand \bibfield  [0]{\@secondoftwo}%
\providecommand \translation [1]{[#1]}%
\providecommand \BibitemOpen [0]{}%
\providecommand \bibitemStop [0]{}%
\providecommand \bibitemNoStop [0]{.\EOS\space}%
\providecommand \EOS [0]{\spacefactor3000\relax}%
\providecommand \BibitemShut  [1]{\csname bibitem#1\endcsname}%
\let\auto@bib@innerbib\@empty
\bibitem [{\citenamefont {Wilkinson}\ \emph {et~al.}(2020)\citenamefont
  {Wilkinson}, \citenamefont {Klobas}, \citenamefont {Prosen},\ and\
  \citenamefont {Garrahan}}]{wilkinson_exact_2020}%
  \BibitemOpen
  \bibfield  {author} {\bibinfo {author} {\bibfnamefont {J.~W.~P.}\
  \bibnamefont {Wilkinson}}, \bibinfo {author} {\bibfnamefont {K.}~\bibnamefont
  {Klobas}}, \bibinfo {author} {\bibfnamefont {T.}~\bibnamefont {Prosen}},\
  and\ \bibinfo {author} {\bibfnamefont {J.~P.}\ \bibnamefont {Garrahan}},\
  }\bibfield  {title} {\bibinfo {title} {Exact solution of the {Floquet}-{PXP}
  cellular automaton},\ }\href {https://doi.org/10.1103/PhysRevE.102.062107}
  {\bibfield  {journal} {\bibinfo  {journal} {Phys. Rev. E}\ }\textbf {\bibinfo
  {volume} {102}},\ \bibinfo {pages} {062107} (\bibinfo {year}
  {2020})}\BibitemShut {NoStop}%
\bibitem [{\citenamefont {{OEIS Foundation
  Inc.}}(2026{\natexlab{a}})}]{oeis_A005251}%
  \BibitemOpen
  \bibfield  {author} {\bibinfo {author} {\bibnamefont {{OEIS Foundation
  Inc.}}},\ }\href {https://oeis.org/A005251} {\bibinfo {title} {Sequence
  {A005251}: $a(0)=0$, $a(1)=a(2)=a(3)=1$; thereafter,
  $a(n)=a(n-1)+a(n-2)+a(n-4)$}},\ \bibinfo {howpublished} {The On-Line
  Encyclopedia of Integer Sequences} (\bibinfo {year}
  {2026}{\natexlab{a}})\BibitemShut {NoStop}%
\bibitem [{\citenamefont {{OEIS Foundation
  Inc.}}(2026{\natexlab{b}})}]{oeis_A000045}%
  \BibitemOpen
  \bibfield  {author} {\bibinfo {author} {\bibnamefont {{OEIS Foundation
  Inc.}}},\ }\href {https://oeis.org/A000045} {\bibinfo {title} {Sequence
  {A000045}: Fibonacci numbers}},\ \bibinfo {howpublished} {The On-Line
  Encyclopedia of Integer Sequences} (\bibinfo {year}
  {2026}{\natexlab{b}})\BibitemShut {NoStop}%
\bibitem [{\citenamefont {{OEIS Foundation
  Inc.}}(2026{\natexlab{c}})}]{oeis_A178715}%
  \BibitemOpen
  \bibfield  {author} {\bibinfo {author} {\bibnamefont {{OEIS Foundation
  Inc.}}},\ }\href {https://oeis.org/A178715} {\bibinfo {title} {Sequence
  {A178715}: Solution to the ``{Select} {All}, {Copy}, {Paste}'' problem}},\
  \bibinfo {howpublished} {The On-Line Encyclopedia of Integer Sequences}
  (\bibinfo {year} {2026}{\natexlab{c}})\BibitemShut {NoStop}%
\bibitem [{\citenamefont {Moudgalya}\ and\ \citenamefont
  {Motrunich}(2022)}]{moudgalya_hilbert_2022}%
  \BibitemOpen
  \bibfield  {author} {\bibinfo {author} {\bibfnamefont {S.}~\bibnamefont
  {Moudgalya}}\ and\ \bibinfo {author} {\bibfnamefont {O.~I.}\ \bibnamefont
  {Motrunich}},\ }\bibfield  {title} {\bibinfo {title} {Hilbert {Space}
  {Fragmentation} and {Commutant} {Algebras}},\ }\href
  {https://doi.org/10.1103/PhysRevX.12.011050} {\bibfield  {journal} {\bibinfo
  {journal} {Phys. Rev. X}\ }\textbf {\bibinfo {volume} {12}},\ \bibinfo
  {pages} {011050} (\bibinfo {year} {2022})}\BibitemShut {NoStop}%
\bibitem [{\citenamefont {Wilf}(2006)}]{wilf_generatingfunctionology_2006}%
  \BibitemOpen
  \bibfield  {author} {\bibinfo {author} {\bibfnamefont {H.~S.}\ \bibnamefont
  {Wilf}},\ }\href {https://doi.org/10.1201/b10576} {\emph {\bibinfo {title}
  {generatingfunctionology}}},\ \bibinfo {edition} {3rd}\ ed.\ (\bibinfo
  {publisher} {A K Peters},\ \bibinfo {address} {Wellesley, MA},\ \bibinfo
  {year} {2006})\BibitemShut {NoStop}%
\bibitem [{Note1()}]{Note1}%
  \BibitemOpen
  \bibinfo {note} {Unlike in the main text, we include one character of each
  wall in the segment definition here.}\BibitemShut {Stop}%
\bibitem [{\citenamefont {Valencia-Tortora}\ \emph {et~al.}(2024)\citenamefont
  {Valencia-Tortora}, \citenamefont {Pancotti}, \citenamefont {Fleischhauer},
  \citenamefont {Bernien},\ and\ \citenamefont
  {Marino}}]{valencia-tortora_rydberg_2024}%
  \BibitemOpen
  \bibfield  {author} {\bibinfo {author} {\bibfnamefont {R.~J.}\ \bibnamefont
  {Valencia-Tortora}}, \bibinfo {author} {\bibfnamefont {N.}~\bibnamefont
  {Pancotti}}, \bibinfo {author} {\bibfnamefont {M.}~\bibnamefont
  {Fleischhauer}}, \bibinfo {author} {\bibfnamefont {H.}~\bibnamefont
  {Bernien}},\ and\ \bibinfo {author} {\bibfnamefont {J.}~\bibnamefont
  {Marino}},\ }\bibfield  {title} {\bibinfo {title} {Rydberg {Platform} for
  {Nonergodic} {Chiral} {Quantum} {Dynamics}},\ }\href
  {https://doi.org/10.1103/PhysRevLett.132.223201} {\bibfield  {journal}
  {\bibinfo  {journal} {Phys. Rev. Lett.}\ }\textbf {\bibinfo {volume} {132}},\
  \bibinfo {pages} {223201} (\bibinfo {year} {2024})}\BibitemShut {NoStop}%
\bibitem [{\citenamefont {Maity}\ and\ \citenamefont
  {Hamazaki}(2024)}]{maity2024kinetically}%
  \BibitemOpen
  \bibfield  {author} {\bibinfo {author} {\bibfnamefont {S.}~\bibnamefont
  {Maity}}\ and\ \bibinfo {author} {\bibfnamefont {R.}~\bibnamefont
  {Hamazaki}},\ }\bibfield  {title} {\bibinfo {title} {Kinetically constrained
  models constructed from dissipative quantum dynamics},\ }\href
  {https://doi.org/10.1103/PhysRevB.110.014301} {\bibfield  {journal} {\bibinfo
   {journal} {Phys. Rev. B}\ }\textbf {\bibinfo {volume} {110}},\ \bibinfo
  {pages} {014301} (\bibinfo {year} {2024})}\BibitemShut {NoStop}%
\bibitem [{\citenamefont {Chen}\ \emph {et~al.}(2026)\citenamefont {Chen},
  \citenamefont {Yan},\ and\ \citenamefont {Wu}}]{chen_area-law_2025}%
  \BibitemOpen
  \bibfield  {author} {\bibinfo {author} {\bibfnamefont {C.}~\bibnamefont
  {Chen}}, \bibinfo {author} {\bibfnamefont {S.}~\bibnamefont {Yan}},\ and\
  \bibinfo {author} {\bibfnamefont {B.}~\bibnamefont {Wu}},\ }\bibfield
  {title} {\bibinfo {title} {Area-law entanglement in quantum chaotic
  systems},\ }\href {https://doi.org/10.1103/m9sq-j42t} {\bibfield  {journal}
  {\bibinfo  {journal} {Phys. Rev. E}\ }\textbf {\bibinfo {volume} {114}},\
  \bibinfo {pages} {034203} (\bibinfo {year} {2026})}\BibitemShut {NoStop}%
\bibitem [{\citenamefont {Gelß}\ \emph {et~al.}(2022)\citenamefont {Gelß},
  \citenamefont {Klus}, \citenamefont {Knebel}, \citenamefont {Shakibaei},\
  and\ \citenamefont {Pokutta}}]{gels_low-rank_2022}%
  \BibitemOpen
  \bibfield  {author} {\bibinfo {author} {\bibfnamefont {P.}~\bibnamefont
  {Gelß}}, \bibinfo {author} {\bibfnamefont {S.}~\bibnamefont {Klus}},
  \bibinfo {author} {\bibfnamefont {S.}~\bibnamefont {Knebel}}, \bibinfo
  {author} {\bibfnamefont {Z.}~\bibnamefont {Shakibaei}},\ and\ \bibinfo
  {author} {\bibfnamefont {S.}~\bibnamefont {Pokutta}},\ }\href@noop {}
  {{\selectlanguage {en}\bibinfo {title} {Low-rank tensor decompositions of
  quantum circuits}}} (\bibinfo {year} {2022}),\ \Eprint
  {https://arxiv.org/abs/2205.09882} {arXiv:2205.09882} \BibitemShut {NoStop}%
\bibitem [{\citenamefont {von~zur Gathen}\ and\ \citenamefont
  {Gerhard}(2013)}]{von_zur_gathen_modern_2013}%
  \BibitemOpen
  \bibfield  {author} {\bibinfo {author} {\bibfnamefont {J.}~\bibnamefont
  {von~zur Gathen}}\ and\ \bibinfo {author} {\bibfnamefont {J.}~\bibnamefont
  {Gerhard}},\ }\href {https://doi.org/10.1017/CBO9781139856065} {\emph
  {\bibinfo {title} {Modern Computer Algebra}}},\ \bibinfo {edition} {3rd}\
  ed.\ (\bibinfo  {publisher} {Cambridge University Press},\ \bibinfo {address}
  {Cambridge},\ \bibinfo {year} {2013})\BibitemShut {NoStop}%
\bibitem [{\citenamefont {von Manteuffel}\ and\ \citenamefont
  {Schabinger}(2015)}]{von_manteuffel_novel_2015}%
  \BibitemOpen
  \bibfield  {author} {\bibinfo {author} {\bibfnamefont {A.}~\bibnamefont {von
  Manteuffel}}\ and\ \bibinfo {author} {\bibfnamefont {R.~M.}\ \bibnamefont
  {Schabinger}},\ }\bibfield  {title} {\bibinfo {title} {A novel approach to
  integration by parts reduction},\ }\href
  {https://doi.org/10.1016/j.physletb.2015.03.029} {\bibfield  {journal}
  {\bibinfo  {journal} {Phys. Lett. B}\ }\textbf {\bibinfo {volume} {744}},\
  \bibinfo {pages} {101} (\bibinfo {year} {2015})}\BibitemShut {NoStop}%
\bibitem [{\citenamefont {Zanardi}\ \emph {et~al.}(2000)\citenamefont
  {Zanardi}, \citenamefont {Zalka},\ and\ \citenamefont
  {Faoro}}]{zanardi_entangling_2000}%
  \BibitemOpen
  \bibfield  {author} {\bibinfo {author} {\bibfnamefont {P.}~\bibnamefont
  {Zanardi}}, \bibinfo {author} {\bibfnamefont {C.}~\bibnamefont {Zalka}},\
  and\ \bibinfo {author} {\bibfnamefont {L.}~\bibnamefont {Faoro}},\ }\bibfield
   {title} {\bibinfo {title} {Entangling power of quantum evolutions},\ }\href
  {https://doi.org/10.1103/PhysRevA.62.030301} {\bibfield  {journal} {\bibinfo
  {journal} {Phys. Rev. A}\ }\textbf {\bibinfo {volume} {62}},\ \bibinfo
  {pages} {030301} (\bibinfo {year} {2000})}\BibitemShut {NoStop}%
\bibitem [{\citenamefont {Zanardi}(2001)}]{zanardi_entanglement_2001}%
  \BibitemOpen
  \bibfield  {author} {\bibinfo {author} {\bibfnamefont {P.}~\bibnamefont
  {Zanardi}},\ }\bibfield  {title} {\bibinfo {title} {Entanglement of quantum
  evolutions},\ }\href {https://doi.org/10.1103/PhysRevA.63.040304} {\bibfield
  {journal} {\bibinfo  {journal} {Phys. Rev. A}\ }\textbf {\bibinfo {volume}
  {63}},\ \bibinfo {pages} {040304} (\bibinfo {year} {2001})}\BibitemShut
  {NoStop}%
\bibitem [{\citenamefont {Bandyopadhyay}\ and\ \citenamefont
  {Lakshminarayan}(2005)}]{bandyopadhyay_entangling_2005}%
  \BibitemOpen
  \bibfield  {author} {\bibinfo {author} {\bibfnamefont {J.~N.}\ \bibnamefont
  {Bandyopadhyay}}\ and\ \bibinfo {author} {\bibfnamefont {A.}~\bibnamefont
  {Lakshminarayan}},\ }\href@noop {} {\bibinfo {title} {Entangling power of
  quantum chaotic evolutions via operator entanglement}} (\bibinfo {year}
  {2005}),\ \Eprint {https://arxiv.org/abs/quant-ph/0504052}
  {arXiv:quant-ph/0504052} \BibitemShut {NoStop}%
\bibitem [{\citenamefont {Prosen}\ and\ \citenamefont
  {Žnidarič}(2007)}]{prosen_is_2007}%
  \BibitemOpen
  \bibfield  {author} {\bibinfo {author} {\bibfnamefont {T.}~\bibnamefont
  {Prosen}}\ and\ \bibinfo {author} {\bibfnamefont {M.}~\bibnamefont
  {Žnidarič}},\ }\bibfield  {title} {\bibinfo {title} {Is the efficiency of
  classical simulations of quantum dynamics related to integrability?},\ }\href
  {https://doi.org/10.1103/PhysRevE.75.015202} {\bibfield  {journal} {\bibinfo
  {journal} {Phys. Rev. E}\ }\textbf {\bibinfo {volume} {75}},\ \bibinfo
  {pages} {015202} (\bibinfo {year} {2007})}\BibitemShut {NoStop}%
\bibitem [{\citenamefont {Prosen}\ and\ \citenamefont
  {Pižorn}(2007)}]{prosen_operator_2007}%
  \BibitemOpen
  \bibfield  {author} {\bibinfo {author} {\bibfnamefont {T.}~\bibnamefont
  {Prosen}}\ and\ \bibinfo {author} {\bibfnamefont {I.}~\bibnamefont
  {Pižorn}},\ }\bibfield  {title} {\bibinfo {title} {Operator space
  entanglement entropy in a transverse {Ising} chain},\ }\href
  {https://doi.org/10.1103/PhysRevA.76.032316} {\bibfield  {journal} {\bibinfo
  {journal} {Phys. Rev. A}\ }\textbf {\bibinfo {volume} {76}},\ \bibinfo
  {pages} {032316} (\bibinfo {year} {2007})}\BibitemShut {NoStop}%
\bibitem [{\citenamefont {Musz}\ \emph {et~al.}(2013)\citenamefont {Musz},
  \citenamefont {Kuś},\ and\ \citenamefont {Życzkowski}}]{musz_unitary_2013}%
  \BibitemOpen
  \bibfield  {author} {\bibinfo {author} {\bibfnamefont {M.}~\bibnamefont
  {Musz}}, \bibinfo {author} {\bibfnamefont {M.}~\bibnamefont {Kuś}},\ and\
  \bibinfo {author} {\bibfnamefont {K.}~\bibnamefont {Życzkowski}},\
  }\bibfield  {title} {\bibinfo {title} {Unitary quantum gates, perfect
  entanglers, and unistochastic maps},\ }\href
  {https://doi.org/10.1103/PhysRevA.87.022111} {\bibfield  {journal} {\bibinfo
  {journal} {Phys. Rev. A}\ }\textbf {\bibinfo {volume} {87}},\ \bibinfo
  {pages} {022111} (\bibinfo {year} {2013})}\BibitemShut {NoStop}%
\bibitem [{\citenamefont {Hahn}\ \emph {et~al.}(2024)\citenamefont {Hahn},
  \citenamefont {Luitz},\ and\ \citenamefont {Chalker}}]{hahn_eigenstate_2024}%
  \BibitemOpen
  \bibfield  {author} {\bibinfo {author} {\bibfnamefont {D.}~\bibnamefont
  {Hahn}}, \bibinfo {author} {\bibfnamefont {D.~J.}\ \bibnamefont {Luitz}},\
  and\ \bibinfo {author} {\bibfnamefont {J.~T.}\ \bibnamefont {Chalker}},\
  }\bibfield  {title} {\bibinfo {title} {Eigenstate {Correlations}, the
  {Eigenstate} {Thermalization} {Hypothesis}, and {Quantum} {Information}
  {Dynamics} in {Chaotic} {Many}-{Body} {Quantum} {Systems}},\ }\href
  {https://doi.org/10.1103/PhysRevX.14.031029} {\bibfield  {journal} {\bibinfo
  {journal} {Phys. Rev. X}\ }\textbf {\bibinfo {volume} {14}},\ \bibinfo
  {pages} {031029} (\bibinfo {year} {2024})}\BibitemShut {NoStop}%
\bibitem [{\citenamefont {Li}\ \emph {et~al.}(2023)\citenamefont {Li},
  \citenamefont {Sala},\ and\ \citenamefont {Pollmann}}]{li2023hilbert}%
  \BibitemOpen
  \bibfield  {author} {\bibinfo {author} {\bibfnamefont {Y.}~\bibnamefont
  {Li}}, \bibinfo {author} {\bibfnamefont {P.}~\bibnamefont {Sala}},\ and\
  \bibinfo {author} {\bibfnamefont {F.}~\bibnamefont {Pollmann}},\ }\bibfield
  {title} {\bibinfo {title} {Hilbert space fragmentation in open quantum
  systems},\ }\href {https://doi.org/10.1103/PhysRevResearch.5.043239}
  {\bibfield  {journal} {\bibinfo  {journal} {Phys. Rev. Res.}\ }\textbf
  {\bibinfo {volume} {5}},\ \bibinfo {pages} {043239} (\bibinfo {year}
  {2023})}\BibitemShut {NoStop}%
\bibitem [{\citenamefont {Zhou}\ \emph {et~al.}(2026)\citenamefont {Zhou},
  \citenamefont {Yang},\ and\ \citenamefont {Chen}}]{zhou_quantum_2026}%
  \BibitemOpen
  \bibfield  {author} {\bibinfo {author} {\bibfnamefont {Z.}~\bibnamefont
  {Zhou}}, \bibinfo {author} {\bibfnamefont {T.-H.}\ \bibnamefont {Yang}},\
  and\ \bibinfo {author} {\bibfnamefont {B.-T.}\ \bibnamefont {Chen}},\
  }\href@noop {} {\bibinfo {title} {Quantum {Hilbert} {Space} {Fragmentation}
  and {Entangled} {Frozen} {States}}} (\bibinfo {year} {2026}),\ \Eprint
  {https://arxiv.org/abs/2604.05218} {arXiv:2604.05218} \BibitemShut {NoStop}%
\bibitem [{\citenamefont {Han}\ \emph {et~al.}(2026)\citenamefont {Han},
  \citenamefont {Hart}, \citenamefont {Khudorozhkov},\ and\ \citenamefont
  {Nandkishore}}]{han_quantum_2026}%
  \BibitemOpen
  \bibfield  {author} {\bibinfo {author} {\bibfnamefont {Y.}~\bibnamefont
  {Han}}, \bibinfo {author} {\bibfnamefont {O.}~\bibnamefont {Hart}}, \bibinfo
  {author} {\bibfnamefont {A.}~\bibnamefont {Khudorozhkov}},\ and\ \bibinfo
  {author} {\bibfnamefont {R.}~\bibnamefont {Nandkishore}},\ }\href@noop {}
  {\bibinfo {title} {Quantum {Fragmentation}}} (\bibinfo {year} {2026}),\
  \Eprint {https://arxiv.org/abs/2604.06461} {arXiv:2604.06461} \BibitemShut
  {NoStop}%
\bibitem [{\citenamefont {{OEIS Foundation
  Inc.}}(2026{\natexlab{d}})}]{oeis_A000073}%
  \BibitemOpen
  \bibfield  {author} {\bibinfo {author} {\bibnamefont {{OEIS Foundation
  Inc.}}},\ }\href {https://oeis.org/A000073} {\bibinfo {title} {Sequence
  {A000073}: {Tribonacci} numbers: $a(n)=a(n-1)+a(n-2)+a(n-3)$ for $n\geq3$
  with $a(0)=a(1)=0$ and $a(2)=1$}},\ \bibinfo {howpublished} {The On-Line
  Encyclopedia of Integer Sequences} (\bibinfo {year}
  {2026}{\natexlab{d}})\BibitemShut {NoStop}%
\bibitem [{\citenamefont {{OEIS Foundation
  Inc.}}(2026{\natexlab{e}})}]{oeis_A116732}%
  \BibitemOpen
  \bibfield  {author} {\bibinfo {author} {\bibnamefont {{OEIS Foundation
  Inc.}}},\ }\href {https://oeis.org/A116732} {\bibinfo {title} {Sequence
  {A116732}: $a(n)=a(n-1)+a(n-2)+a(n-3)-a(n-4)$ with $a(0)=a(1)=a(2)=0$,
  $a(3)=1$}},\ \bibinfo {howpublished} {The On-Line Encyclopedia of Integer
  Sequences} (\bibinfo {year} {2026}{\natexlab{e}})\BibitemShut {NoStop}%
\bibitem [{\citenamefont {Mazur}(1969)}]{mazur_non-ergodicity_1969}%
  \BibitemOpen
  \bibfield  {author} {\bibinfo {author} {\bibfnamefont {P.}~\bibnamefont
  {Mazur}},\ }\bibfield  {title} {\bibinfo {title} {Non-ergodicity of phase
  functions in certain systems},\ }\href
  {https://doi.org/10.1016/0031-8914(69)90185-2} {\bibfield  {journal}
  {\bibinfo  {journal} {Physica (Utrecht)}\ }\textbf {\bibinfo {volume} {43}},\
  \bibinfo {pages} {533} (\bibinfo {year} {1969})}\BibitemShut {NoStop}%
\bibitem [{\citenamefont {Suzuki}(1971)}]{suzuki_ergodicity_1971}%
  \BibitemOpen
  \bibfield  {author} {\bibinfo {author} {\bibfnamefont {M.}~\bibnamefont
  {Suzuki}},\ }\bibfield  {title} {\bibinfo {title} {Ergodicity, constants of
  motion, and bounds for susceptibilities},\ }\href
  {https://doi.org/10.1016/0031-8914(71)90226-6} {\bibfield  {journal}
  {\bibinfo  {journal} {Physica (Utrecht)}\ }\textbf {\bibinfo {volume} {51}},\
  \bibinfo {pages} {277} (\bibinfo {year} {1971})}\BibitemShut {NoStop}%
\end{thebibliography}%

\end{document}


\title{SUPPLEMENTAL MATERIAL \\ \vspace{0.5em} Logarithmically bounded entanglement\\ in asymmetrically constrained quantum circuits}

\author{Maximilian Müllenbach}
\author{Tom Bienaimé}
\author{Shannon Whitlock}
\thanks{Contact author: whitlock@unistra.fr}
\affiliation{European Center for Quantum Sciences (CESQ-ISIS, UMR7006), University of Strasbourg and CNRS, 23 Rue du Loess, 67200 Strasbourg, France}

\maketitle

\tableofcontents

\section{Krylov sector scalings}
\label{sm:sec:sectors}

\subsection{Numerical census}
\label{sm:sec:census}

\begin{figure*}[t]
  \centering
  \includegraphics[width=\textwidth]{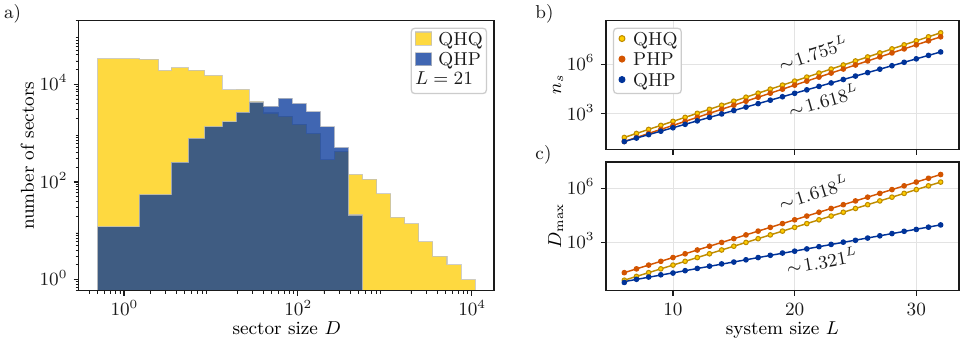}
  \caption{\textbf{Krylov sectors of QHQ, PHP and QHP.} \textbf{(a)} Distribution of sector sizes $D$ at $L=21$ for QHQ and QHP. \textbf{(b)} Number of sectors $n_s$ and \textbf{(c)} largest sector dimension $D_{\max}$ against $L$. Lines are exponential fits with the fitted scaling bases indicated, agreeing with the exact asymptotic rates $\rho^2\approx1.7549$ (plastic ratio $\rho$), $\phi\approx1.6180$ (golden ratio) and $4^{1/5}\approx1.3195$ up to small $L$ effects.}
  \label{sm:fig:census}
\end{figure*}

We determine the Krylov sectors by finding the connected components of the transition graph $T_{ij}=|\bra{i}\hat U_C\ket{j}|^2$ of one cycle $\hat U_C$ in the computational basis. \Cref{sm:fig:census} shows the result for the symmetric constraints QHQ (rule 108) and PHP (rule 201) and for the asymmetric constraint QHP (rule 156) with open boundary conditions and virtual chain end neighbors in state $\ket{0}$. Its mirror image PHQ (rule 198) has identical statistics. The two classes differ in the distribution of sector sizes [\cref{sm:fig:census}(a), $L=21$]. For QHQ, the largest sector, the Fibonacci space without 00 pairs of dimension $F_L$, which maps to that of the Floquet-PXP automaton under a global spin flip \cite{wilkinson_exact_2020}, is separated from the bulk of a broad distribution that spans multiple decades. For QHP, the sizes span a narrower range without a dominant sector. All three automata are strongly fragmented. We fit the scaling bases and find that the number of sectors grows as $n_s\sim1.755^L$ for QHQ and PHP and as $n_s\sim1.618^L$ for QHP [\cref{sm:fig:census}(b)], and the largest sector grows as $D_{\max}\sim1.618^L$ for QHQ and PHP and as $D_{\max}\sim1.321^L$ for QHP [\cref{sm:fig:census}(c)]. For all reported system sizes, the counts coincide with known integer sequences with different offsets: $n_s^\mathrm{QHQ}(L)=a(L+3)$ and $n_s^\mathrm{PHP}(L)=a(L+2)$ with $a$ being every second Padovan number (A005251 \cite{oeis_A005251}), $n_s^\mathrm{QHP}(L)=F_{L+2}$, $D_{\max}^\mathrm{QHQ}(L)=F_L$ and $D_{\max}^\mathrm{PHP}(L)=F_{L+2}$, with $F_k$ the Fibonacci numbers (A000045 \cite{oeis_A000045}), and $D_{\max}^\mathrm{QHP}(L)$ is the sequence A178715 \cite{oeis_A178715}, the maximal product $\prod_i(k_i-1)$ over all compositions $L+1=\sum_ik_i$. The last identity is the maximum packing problem of \cref{sm:sec:packing}, with segments of $l_i=k_i-2$ sites each preceded by a 01 wall. These rates agree with the exact values from the counting of invariant patterns in \cref{sm:sec:counting,sm:sec:packing}, which give $\rho^2\approx1.7549$, with $\rho$ the plastic ratio, $\phi\approx1.6180$, the golden ratio, and $4^{1/5}\approx1.3195$ for $D_{\max}$ of QHP, where the latter gives the true asymptotic scaling and the fit suffers from irregularities at small $L$.

\subsection{Counting sectors}
\label{sm:sec:counting}
The above scalings hold for any gate $\hat V$ that is neither diagonal, where every state is frozen, nor anti-diagonal, where the deterministic dynamics splits the sectors further into permutation cycles. For such gates, every sector is uniquely labeled by a wall configuration and we can count them combinatorially. To that end, we use the method of generating functions, i.e. formal power series, for the sequences $n_s(L)$ \cite{moudgalya_hilbert_2022,wilf_generatingfunctionology_2006}.

\emph{Asymmetric rules.} For QVP, the frozen walls are of the form $01$ with single kinks in between and possibly leading zeros due to the boundary conditions. Including the virtual site $s_0$, the chain can be read as a string of length $L+1$ of the form
\begin{align}
    \underbrace{\tw{0}\cdots\tw0}_{\text{lead: }p\ge0\text{ zeros}}\;
\blk{01\,S_{l_1}}\;\blk{01\,S_{l_2}}\;\cdots\;\blk{01\,S_{l_k}}
\end{align}
with $S_l$ a kink segment of $l$ sites. Each piece gives a certain contribution to the formal power series that is the generating function $\sum_{L\geq0}{n_s(L)}x^{L+1}$. The run of leading zeros $0^p$, $p\geq0$ gives $1+x+x^2+\dots = 1/(1-x)$ and the combination of a wall $01$ ($x^2$) and a segment $S_l$ (with segment length counting $F(x)=1+x+x^2+\dots=1/(1-x)$) gives $x^2F(x)$. Repeating these $(01S_{l_i})$ blocks gives $1/(1-x^2F(x))$, and by inserting $F(x)$ and simplifying, we obtain
\begin{align}
\sum_{L\geq0}n_s(L)\,x^{L+1}&=\frac{1}{1-x}\frac{1}{1-x^2F(x)}-1\label{sm:eq:genfun}\\
&=\frac{1}{1-x-x^2}-1\\
&=x+2x^2+3x^3+5x^4+8x^5+\dots
\end{align}
where the $-1$ removes the empty string. An equivalent recurrence relation $n_s(L)=n_s(L-1)+n_s(L-2)$ can be read off from the denominator and the number of Krylov sectors in the QVP model follows the Fibonacci sequence $n_s(L)=F_{L+2}\sim\phi^L$, with $F_k$ the Fibonacci numbers. Generally, the asymptotic scaling of a sequence is given by the inverse of the smallest positive root of the denominator. The mirror rule PVQ is equivalent.

\emph{Symmetric rules.} For QVQ, two neighboring zeros are frozen but isolated zeros can move in a stretch of ones. This is the so-called Fibonacci space of the spin-flipped Floquet-PXP model \cite{wilkinson_exact_2020}. The end sites $s_1$ and $s_L$ are never acted on since the virtual neighbors are in the $\ket{0}$ state. The extended string $s_0s_1\cdots s_L s_{L+1}$ is most convenient to work with. We thus need to count 

\begin{align}
&\underbrace{\tw0^{a}}_{\text{left end run, }a\geq1}\ \blk{\text{active}_1}\ \underbrace{\tw0^{m_1}}_{\text{frozen, }m_1\geq2}\ \blk{\text{active}_2}\nonumber\\
&\qquad\cdots\ \underbrace{\tw0^{m_{k-1}}}_{\text{frozen, }\geq2}\ \blk{\text{active}_k}\ \underbrace{\tw0^{b}}_{\text{right end run, }b\geq1}
\end{align}

where each active segment has length $\geq 1$, begins and ends with $1$, and contains no $00$. Let $A=x/(1-x)$ denote an active segment, $B=x/(1-x)$ be a left or right end run, and $I=x^2/(1-x)$ an inner frozen run. The pattern then reads $BA(IA)^{k-1}B$ for $k\geq1$ active segments. Adding the fully inactive state of all zeros (at least 2), and simplifying the expressions, the generating function reads
\begin{align}
    \sum_{L\geq0}{n_s(L)x^{L+2}}&=\frac{x^2}{1-x}+B^2A\frac{1}{1-IA}\\
    &=\frac{x^2(1+x^2)}{1-2x+x^2-x^3}\\
    &=x^2+2x^3+4x^4+7x^5+12x^6+\dots
\end{align}

The recurrence is then $n_s(L)=2n_s(L-1)-n_s(L-2)+n_s(L-3)$ and the numbers are every second Padovan number, $n_s^\mathrm{QVQ}(L)=a(L+3)$ with $a$ the sequence A005251 \cite{oeis_A005251}. The smallest positive pole is at $x=\rho^{-2}$, where $\rho^2\approx1.7549$ is the real root of $z^3-2z^2+z-1=0$ and $\rho\approx1.3247$ the plastic ratio. The number of Krylov sectors then grows as $n_s(L)\sim\rho^{2L}$.

QVQ is related to PVP by a global spin flip, except for the boundary conditions, and the same construction gives $n_s^\mathrm{PVP}(L)=n_s^\mathrm{QVQ}(L-1)=a(L+2)$. The largest QVQ sector is a single active segment spanning the whole chain ($0\,[\rm active]\,0$). Its end sites are frozen in $1$, and the $L-2$ inner sites form the Fibonacci space without $00$ pairs, of dimension $F_{(L-2)+2}=F_L$. The largest PVP sector is the Fibonacci space of all $L$ sites without $11$ pairs, of dimension $F_{L+2}$. Both grow as $\phi^L$.

\subsection{Maximum packing problem}
\label{sm:sec:packing}
The largest sector for QVP is found as a maximum over wall sets, so we optimize under a constraint rather than count. As in \cref{sm:sec:counting}, we read the chain including the virtual site $s_0$ as $0^p(01S_{l_1})(01S_{l_2})\cdots(01S_{l_k})$, i.e.\ as $k$ segments $S_{l_i}$ of lengths $(l_i)_{1\leq i\leq k}$, each preceded by a wall. The lead run $0^p$ is frozen and only uses up sites, so the maximum has $p=0$. Each segment hosts a single kink, $1^j0^{l_i-j}$ with $0\leq j\leq l_i$, and has a local Hilbert space dimension $d_i=l_i+1$, and the total dimension of the Krylov sector is given by
\begin{align}
    D = \prod_{i=1}^{k} (l_{i} + 1).
\end{align}
To find the scaling of the largest possible Krylov sector we must maximize $D$ under the constraint of a fixed chain length
\begin{align}
    \sum_{i=1}^{k} (l_{i} + 2) = L+1
\end{align}

The largest sector dimension $D_{\max}$ is the maximum of $D$ over all wall sets. Each block $01S_l$ occupies $l+2$ sites and contributes a factor $l+1$ to $D$, so that if all segments have length $l$, the sector dimension grows with the rate $b(l)=(l+1)^{1/(l+2)}$ per site. Treating $l$ as continuous, $f(x)=\ln b=\frac{\ln x}{x+1}$ with $x=l+1$ is maximal at the solution of the transcendental equation $\ln x=1+\frac{1}{x}$, being $x^*\approx3.5911$, i.e.\ $l^*\approx2.5911$, which would give $b=e^{1/x^*}\approx1.3211$. The segment lengths are, however, integers. Comparing $b(2)=3^{1/4}\approx1.3161$, $b(3)=4^{1/5}\approx1.3195$ and $b(4)=5^{1/6}\approx1.3077$, the optimal segment length is $l=3$. It is strictly optimal if $L+1$ is divisible by $l+2=5$. Otherwise the remainder is absorbed by a few segments of length 2, so that at finite $L$ the largest sector consists of a mixture of segments of length 2 and 3.

Explicitly, the largest sector has $y$ segments of length 2 and $(L+1-4y)/5$ segments of length 3, which gives
\begin{align}
    D_{\max}(L)=3^{y}\,4^{(L+1-4y)/5},
\end{align}
with $y\equiv4(L+1)\pmod 5$, for all $L\geq11$, in agreement with the sequence A178715 \cite{oeis_A178715}. Hence $D_{\max}(L+5)=4D_{\max}(L)$ and the thermodynamic scaling is
\begin{align}
    D_{\max}\sim4^{L/5}\approx1.3195^L,
\end{align}
confirming our numerical observation in \cref{sm:fig:census}(c), where the fitted base $1.321$ lies slightly above $4^{1/5}$ due to small $L$. In contrast to the symmetric models, where a single active region carries a whole Fibonacci space and $D_{\max}\sim\phi^L$, each QVP segment carries only its $l+1$ kink states, so that the largest sector is a product of many short segments.

\section{Operator Schmidt rank}

\subsection{Statement}
We consider an open chain of $L$ qubits with virtual neighbors $\ket{s_0}=\ket{s_{L+1}}=\ket{0}$ beyond its ends. Let $\hat{U}$ be any product of (1,0)-controlled operations
\begin{align}
    \hat{U}_i = \hat{Q}_{i-1}\hat{V}_i\hat{P}_{i+1}+\left(\mathds{1}-\hat{Q}_{i-1}\mathds{1}_i\hat{P}_{i+1}\right),
\end{align}
i.e. any product of gates
\begin{center}
\begin{quantikz}
    & \ctrl{1} & \\
    & \gate{V_i} & \\
    & \octrl{-1} &
\end{quantikz}.
\end{center}
Then the operator Schmidt rank of $\hat U$ across the
bond $(m|m+1)$ obeys
\begin{align}
&\chi_m\le L+1\nonumber\\
&\quad+\min\big\{m(m-1),\,2+(L-m)(L-m-1)\big\},
\label{sm:eq:ceiling}
\end{align}
and
\begin{align}
\max_m\chi_m\le
\begin{cases}(L^2+15)/4, & L\ \text{odd},\\ (L^2+2L+4)/4, & L\ \text{even}.\end{cases}
\end{align}
Note that the $\hat{V}_i$ may differ from site to site, from step to step, and may be applied in any order. 

\subsection{Proof}
\label{sm:sec:proof}
The proof is purely kinematic and, like the statement itself, does not make use of the time evolution. We describe the different configurations allowed by the QVP constraint at the cut and count the terms entering the decomposition
\begin{align}
\hat U=\sum_{\nu}\hat A_{\nu}\otimes\hat B_{\nu}
\label{sm:eq:osr}
\end{align}
across a cut $(m|m+1)$ with $\hat A_\nu$ acting on $\mathcal{A}=\{1,\dots,m\}$ and $\hat B_\nu$ acting on $\mathcal{B}=\{m+1,\dots,L\}$.

The smallest possible number of terms is the operator Schmidt rank $\chi_m(\hat U)$. It equals the rank of the matrix $M_{(ii'),(jj')}=\langle i\,j|\hat U|i'\,j'\rangle$ (with $i,i'$ labeling basis states of $\mathcal A$ and $j,j'$ of $\mathcal B$), and it is the bond dimension that an exact MPO of $\hat U$ needs at the bond $(m|m+1)$. We use two elementary facts, namely subadditivity $\chi_m(\hat U_1+\hat U_2)\le\chi_m(\hat U_1)+\chi_m(\hat U_2)$ and that $\chi_m(\hat U)\le\min\{n_{\rm left},n_{\rm right}\}$ if the $\hat A_\nu$, resp. $\hat B_\nu$ take only $n_{\rm left}$, resp. $n_{\rm right}$ distinct values.

As in the main text, any computational basis state gives rise to a wall configuration defined by the wall positions $\{w\}=\{j\in\{0,\dots,L\}\ |\ (s_j,s_{j+1})=(0,1)\}$, where $j$ labels the bond between sites $j$ and $j+1$. An operation on qubit $i$ acts only if $(s_{i-1},s_{i+1})=(1,0)$ and only changes $s_i$. $\{w\}$ is conserved under the action of $\hat U$. With $\Pi_{\{w\}}$ the projector onto the configurations with walls $\{w\}$, every operation commutes with every $\Pi_{\{w\}}$, and so we can block-diagonalize
\begin{align}
\hat{U}=\sum_{\{w\}}\Pi_{\{w\}}\,\hat{U}\,\Pi_{\{w\}}.
\label{sm:eq:blockdiag}
\end{align}
Between two walls at positions $j<j'$, the constraint allows only a linear number of states between the two. The first site of that segment is $a=j+1$ and the last site $b=j'$ \footnote{Unlike in the main text, we include one character of each wall in the segment definition here.} and any state represents a mobile 10 kink of the form $\ket{x}_{ab}=\ket{1^{x+1}0^{l+1-x}}$ with $x=0,\dots,l$ and $l=b-a-1$. Operations act non-trivially only within the kink space $\mathcal K_{ab}=\mathrm{span}\{\ket{x}_{ab}\}$ of dimension $l+1=b-a$. The open chain boundary condition adds a special case. Since $s_0=0$, the first qubit is never acted on and $s_1=0$ gives rise to a run of static zeros until the first wall at $p$ or the chain end. The right end $s_{L+1}=0$ of the chain closes the preceding kink space with $b=L+1$. 

We cut the chain at bond position $(m|m+1)$ and regroup the wall configurations according to three cases: (i) A wall sits on the cut $m\in\{w\}$, (ii) the cut lies in a static run of leading zeros until the first wall at position $p\geq m+1$ or, without any wall, until the chain end, and (iii) the cut lies inside a segment $[a,b]$ with $a\le m < b$ (including the open right end). This way, we reorder \cref{sm:eq:blockdiag} as 
\begin{align}
\hat{U}=\hat{U}_{\rm w}+\sum_{p}\hat{U}^{(0)}_{p}
+\sum_{a\le m<b}\hat{U}_{ab}
\label{sm:eq:cases}
\end{align}
and proceed to bound the Schmidt rank for the three cases individually.

\begin{itemize}
\item[(i)] In the case of a wall on the cut, $s_m=0$ and $s_{m+1}=1$ are frozen and no information can cross. The gates on the sites $m$ and $m+1$ never act, and those on $m-1$ and $m+2$ see fixed neighbors, so that $\hat{U}_{\rm w}=\hat U_{\mathcal A}\otimes\hat U_{\mathcal B}$ with Schmidt rank 1.

\item[(ii)] The run $1,\dots,p$ stays $|0\cdots0\rangle$, so
$\hat{U}^{(0)}_p=|0\cdots0\rangle\langle0\cdots0|_{1\dots m}\otimes
\left(|0\cdots0\rangle\langle0\cdots0|_{m+1\dots p}\otimes\hat Y_p\right)$, with $\hat Y_p$ the evolution of the qubits $p+1,\dots,L$ with $s_{p+1}=1$. The all-zero chain without any wall is included as $p=L$ with trivial $\hat Y_L$, so that $p\in\{m+1,\dots,L\}$. Each $\hat{U}^{(0)}_p$ has Schmidt rank 1 across the cut and, since all of them share the left factor $|0\cdots0\rangle\langle0\cdots0|_{1\dots m}$, so does their sum. We nevertheless keep track of the distinct right factors, whose number equals the number of right end positions $n_b$, because they can be merged with terms of case (iii).

\item[(iii)] If a segment $[a,b]$ contains the cut, the argument of case (i) applies to the walls at both of its ends, and the ordered product splits into
\begin{align}
\hat{U}_{ab}=\hat X_a\otimes\hat G_{ab}\otimes\hat Y_b
\label{sm:eq:segment}
\end{align}
with $\hat X_a$ acting on qubits $1,\dots,a-1$ and $s_{a-1}=0$, $\hat Y_b$ acting on qubits $b+1,\dots,L$ and $s_{b+1}=1$, and $\hat G_{ab}$ incorporating the action on $\mathcal K_{ab}$ and determining the rank.
\end{itemize}

Any state in $\mathcal K_{ab}$ has Schmidt rank at most 2 across the cut, since either the right part is $\ket{0\cdots0}$ or the left part is $\ket{1\cdots1}$. Writing $\hat G_{ab}=\sum_x\ket{x}\bra{x}\hat G_{ab}$ with product states $\ket{x}\in\mathcal{K}_{ab}$, its operator Schmidt rank is thus at most $2(b-a)$, and we obtain an immediate $\mathcal{O}(L^3)$ bound from multiplying with the number of possible left and right wall positions. For the tighter quadratic bound, we need to count factors based on where the mobile kink moves with respect to the cut. We split $\hat{G}_{ab}$ into four blocks $\hat{G}_{ab}^{LL}$ (kink stays left of the cut), $\hat{G}_{ab}^{RR}$ (kink stays right of the cut), $\hat{G}_{ab}^{LR}$ (kink moves from left to right of the cut), and $\hat{G}_{ab}^{RL}$ (kink moves from right to left of the cut). A kink on the cut, $1\cdots1|0\cdots0$, is counted as left.
\begin{itemize}
    \item[-] $\hat{G}_{ab}^{LL}$: Every term of $\hat X_a\otimes\hat{G}_{ab}^{LL}\otimes\hat Y_b$ shares the right factor $\ket{0\dots0}\bra{0\dots0}_{m+1\dots b}\otimes\hat Y_b$ and thus the rank obtained from this group of terms is bounded by the number of right end positions $n_b$. These can be regrouped with the terms $\sum_p{\hat{U}_p^{(0)}}$, since the right factors coincide. The right factor of $\hat U_p^{(0)}$ equals that of the segments with $b=p$ for $p\leq L-1$, and that of the all-zero chain ($p=L$) equals that of the segments with the open right end $b=L+1$, giving a joint $n_b$ bound.

    \item[-] $\hat{G}_{ab}^{RR}$: Analogously, every term of $\hat X_a\otimes\hat{G}_{ab}^{RR}\otimes\hat Y_b$ shares the left factor $\hat L_a=\hat X_a\otimes\ket{1\dots1}\bra{1\dots1}_{a\dots m}$. The terms of $\hat G_{ab}^{LR}$ with the kink on the cut before the action and $\hat G_{ab}^{RL}$ with the kink on the cut after the action share this same left factor and are included in this group. The rank obtained from this group of terms is then bounded by the number of left end positions $n_a$.

    \item[-] $\hat{G}_{ab}^{LR}$: There are multiple possible left and right factors now counting where the kink can be before and after the action of $\hat G_{ab}^{LR}$. There are $m-a$ left factors $\hat X_a\otimes\ket{1\cdots1}\bra{1^{x'+1}0^{m-a-x'}}$ with $x'\in\{0,\dots,m-a-1\}$, and $(b-m-1)$ analogous right factors. The rank obtained from this group is then bounded by $\min\left(\sum_a(m-a),\sum_b(b-m-1)\right)$.

    \item [-] $\hat{G}_{ab}^{RL}$: The rank is bounded analogously to $\hat{G}_{ab}^{LR}$, but they cannot be regrouped. This gives a second contribution $\min\left(\sum_a(m-a),\sum_b(b-m-1)\right)$.
\end{itemize}

All together, counting the cases in \cref{sm:eq:cases} results in 
\begin{align}
\chi_m\le{}&1+n_b+n_a\nonumber\\
&+2\min\Big\{\sum_a(m-a),\ \sum_b(b-m-1)\Big\},
\label{sm:eq:count}
\end{align}
where $a$ runs over the possible left ends and $b$ over the possible right ends of a segment that
contains the cut, i.e.\ $a\in\{1,\dots,m\}$ and $b\in\{m+1,\dots,L-1\}\cup\{L+1\}$, where $b=L$ is impossible because $s_{L+1}=0$. Taking into account the open boundary conditions, $n_a = m$ and $n_b=L-m$, and the sums evaluate to
\begin{align}
&\sum_{a=1}^{m}(m-a)=\frac{m(m-1)}{2},\\
&\sum_{b=m+1}^{L-1}(b-m-1)+(L-m)\nonumber\\
&\qquad=1+\frac{(L-m)(L-m-1)}{2},
\end{align}
where the separate term $L-m$ stems from the open right end $b=L+1$. Inserting these into Eq.~\eqref{sm:eq:count} gives
\begin{align}
&\chi_m\le L+1\nonumber\\
&\quad+\min\big\{m(m-1),\ 2+(L-m)(L-m-1)\big\},
\end{align}
and proves the first inequality of the statement. The maximum over $m$ occurs at $m=(L+1)/2$ for odd $L$, evaluating the minimum in the formula to $2+(L-1)(L-3)/4$, and at $m=L/2$ for even $L$, evaluating the minimum to $L(L-2)/4$. This finally yields $\chi_m\le(L^2+15)/4$ for odd $L$ and $\chi_m\le(L^2+2L+4)/4$ for even $L$.\qed

\subsection{Hamiltonian models}
\label{sm:sec:continuous}
The quadratic bound \cref{sm:eq:ceiling} carries over to Hamiltonian models with a similar asymmetric constraint, whereas the quantum fragmentation generically does not. Such models have been used to describe a staggered Rydberg chain with a single drive (QXP) \cite{valencia-tortora_rydberg_2024}, a spin chain under strong two-site dissipation (PXQ) \cite{maity2024kinetically}, and a Floquet-driven variant of the PXQ type, studied in the single-kink sector \cite{chen_area-law_2025}. Up to mirroring and additive constants, all three are special cases of
\begin{align}
\hat H={}&\sum_{i=2}^{L}\Omega_i\,\hat Q_{i-1}\hat X_i\hat P_{i+1}+\sum_ih_i\hat Q_i\nonumber\\
&+\sum_i\left(J_i\hat Q_i\hat Q_{i+1}+K_i\hat Q_i\hat Q_{i+2}\right)
\label{sm:eq:ham}
\end{align}
with $\hat P_{L+1}\equiv\mathds{1}$, real couplings that may depend on time, and flips that may carry a phase, $\hat X_i\to\cos\varphi_i\hat X_i+\sin\varphi_i\hat Y_i$. Like the gates, $\hat H$ commutes with every wall projector $\Pi_{\{w\}}$, since the kinetic term flips a site under the same condition and all other terms are diagonal. Within a wall configuration, an interaction of range at most two from a mobile site reaches at most a frozen site of the adjacent wall, so that $\hat H$ splits into commuting parts, one per segment. Hence $e^{-i\hat Ht}$, and its time-ordered counterpart, conserves the walls and factorizes as in \cref{sm:eq:segment}, with a factor $\hat G_{ab}$ that depends only on $a$ and $b$, which is all the proof of \cref{sm:eq:ceiling} uses. Interactions of range three would couple neighboring segments. 

\Cref{sm:tab:ham} lists the parameters of the three models. Unlike the circuits of the main text, the Floquet model of Ref.~\cite{chen_area-law_2025} is driven in continuous time. Its period operator is the time-ordered exponential of $\hat H(t)$ rather than a product of two gate layers. Splitting each short time step into the flips on even sites, those on odd sites, which commute among themselves, and the diagonal field gives a brickwork circuit of PVQ gates that changes from step to step, interleaved with single-site phases. The end sites flip as well, with the missing neighbor treated as $\ket{0}$ on the left and $\ket{1}$ on the right. After mirroring, the flip of the first site, conditioned only on $s_2=0$, acts like a frozen excited site at position 0, so that the bound holds with $L\to L+1$ and $m\to m+1$.

\begin{table}
  \centering
  \begin{adjustbox}{max width=\columnwidth}
  \begin{tabular}{lccccc}
    \hline\hline
    Model & $\Omega_i$ & $\varphi_i$ & $h_i$ & $J_i$ & $K_i$ \\ \hline
    QXP, Valencia-Tortora et~al.~\cite{valencia-tortora_rydberg_2024} & $\Omega_1/2$ & 0 & $\varepsilon$ & 0 & $V_{\rm NNN}$ \\
    PXQ, Maity et~al.~\cite{maity2024kinetically} & $J$ & 0 & $-h-4V$ & $4V$ & 0 \\
    Floquet PXQ, Chen et~al.~\cite{chen_area-law_2025} & $J(t)$ & $\varphi(t)$ & $2A(t)$ & 0 & 0 \\
    \hline\hline
  \end{tabular}
  \end{adjustbox}
  \caption{Parameters of \cref{sm:eq:ham} for the three models, in the notation of the original works: the Rabi frequency $\Omega_1$, the detuning $\varepsilon$ and the next-nearest-neighbor interaction $V_{\rm NNN}$ \cite{valencia-tortora_rydberg_2024}; the flip amplitude $J$, the field $-\frac h2\hat\sigma^z_i$ and the interaction $V\hat\sigma^z_i\hat\sigma^z_{i+1}$ \cite{maity2024kinetically}; and the drive amplitude $J(t)$, the drive phase $\varphi(t)$ and the field $A(t)\hat\sigma^z_i$ \cite{chen_area-law_2025}, with $\hat\sigma^z_i=2\hat Q_i-\mathds{1}$. The PXQ values hold away from the chain ends.}
  \label{sm:tab:ham}
\end{table}

The quantum fragmentation, in contrast, relies on rank-deficient generators, whereas the kinetic terms act as hops $\Omega_i(\ket{x-1}\bra{x}+\mathrm{h.c.})$ with nonzero eigenvalues $\pm\Omega_i$. As for gates without a unit eigenvalue, segments with $l\geq2$ then conserve only their walls (\cref{sm:sec:segment}), and the fragmentation is classical. Dark states require fine-tuning. For the kink, the nearest-neighbor interaction only shifts the fields, up to a term $\hat H_\mathrm{w}=-\sum_iJ_i\hat P_i\hat Q_{i+1}$ that depends only on the walls, whereas the next-nearest-neighbor interaction also enters the kinetic terms,
\begin{align}
\hat H={}&\sum_{i=2}^{L}\hat Q_{i-1}\left(\Omega_i\hat X_i-K_{i-1}\right)\hat P_{i+1}\nonumber\\
&+\sum_i\left(h_i+J_{i-1}+K_i\right)\hat Q_i+\hat H_\mathrm{w},
\label{sm:eq:hamrk}
\end{align}
with $J_0=K_L=0$. For $|\Omega_i|=|K_{i-1}|$, each term of the first sum annihilates one superposition of the two kink positions it connects, $\ket{x-1}+r\ket{x}$ with $r=K_{i-1}/\Omega_i=\pm1$. If the remaining fields also vanish, every segment has exactly one state that is annihilated by all of its terms, i.e., a dark state, which is furthermore entangled for $l\geq2$, and the fragmentation is quantum. Since $|r|=1$, as for $\hat V=\hat X$, it nevertheless adds nothing to the Mazur bound of $\hat Z_i$ (\cref{sm:sec:mazurX}). Of the three models, only that of Valencia-Tortora et~al.\ can be tuned to this point, by $\varepsilon=-V_{\rm NNN}$ and $|\Omega_1|=2|V_{\rm NNN}|$, except in the segment at the open end, where the field on the last site remains. This point lies outside the regime $\Omega_1\gg V_{\rm NNN}$ they consider.

\subsection{Entanglement of evolved product states}
Since $\chi_m$ bounds the factor by which $\hat U$ multiplies the Schmidt rank of any state, an evolved product state has $S\le\ln\chi_m<2\ln L$. However, we can easily tighten this bound to $S\leq \ln(L+1)$. A computational basis state has definite walls, so that only the segment containing the cut contributes and its Schmidt rank is at most 2, as for every state in $\mathcal K_{ab}$. A general product state superposes many wall configurations, but its Schmidt rank still stays at most $L+1$ at every cut. Since both the initial state and $\hat U$ factorize over segments, summing the evolved state over all wall configurations to the left of a segment $[a,b]$ gives a state $\ket{\mathcal L_a}$ that depends only on $a$, and likewise $\ket{\mathcal R_b}$ to its right depends only on $b$. We sort the components by what lies at the cut. A wall on the cut gives a single product term. Otherwise the cut lies in a segment $[a,b]$ whose kink is either at or to the right of the cut, so that the left part is $\ket{\mathcal L_a}\ket{1\dots1}_{a\dots m}$, or to the left of it, so that the right part is $\ket{0\dots0}_{m+1\dots b}\ket{\mathcal R_b}$, which also covers the case of the cut on a leading zero run. Collecting the terms with the same left part, one for each of the $m$ values of $a$, and those with the same right part, one for each of the $L-m$ values of $b$, writes the state as a sum of $1+m+(L-m)=L+1$ products.

\subsection{Light-cone bound at finite time}

\label{sm:sec:lightcone}
For the brickwork evolution $\hat U_C(t)=\hat U_C^t$, causality sharpens the bound at times $t<L/2$ to
\begin{align}
\chi_m(t)\le t^2+3t+3
\label{sm:eq:lightcone}
\end{align}
for every cut $m$ and every gate, so that $S(t)\le2\ln t+\mathcal{O}(1)$ for product states. However, this bound is not tight.

\emph{Proof.} In the $2t$ layers of $\hat U_C^t$, a gate with target $i$ writes only site $i$ and reads only $\{i-1,i,i+1\}$, so that influence spreads by at most one site per layer. We call a gate crossing if it acts across the cut, i.e., if its target is $m$ or $m+1$. Splitting factors in $\hat U_C^t$, gates outside the forward light cone of the crossing gates can be applied first, and those outside their backward light cone last, each on one side of the cut, which leaves the operator Schmidt rank unchanged. Hence $\chi_m(\hat U_C^t)=\chi_m(\hat D)$, with $\hat D$ the gates in the causal diamond where both cones overlap, i.e., in the window $\{m-t+1,\dots,m+t\}$, with the adjacent sites as unchanged controls. No gate of $\hat D$ targets these two sites, so $\hat D$ is itself a product of QVP gates on the open chain of the $2t+2$ sites $m-t,\dots,m+t+1$, cut after its $(t+1)$th site. \Cref{sm:eq:ceiling} with $L=2t+2$ and $m=t+1$ then gives
\begin{align}
\chi_m(\hat D)\le2t+3+t(t+1)=t^2+3t+3.
\end{align}
Near the chain ends the window is truncated and the bound only improves.\qed

\subsection{Numerical MPO and operator entanglement entropy}
\label{sm:sec:choi}
We obtain the exact MPO of $\hat U_C(t)$ directly from the circuit \cite{gels_low-rank_2022}. For the brickwork evolution with a uniform gate, the factorization of $\hat U_C(t)$ over wall configurations and segments reduces it to the single-kink propagators $\hat u_s^t$ of $\mathcal O(L)$ distinct segments, which depend only on the segment length, its parity and whether it reaches the open end. Diagonalizing these matrices of size at most $L$ gives the exact MPO at any depth at a cost independent of $t$.

\begin{figure}
    \centering
    \includegraphics[scale=1]{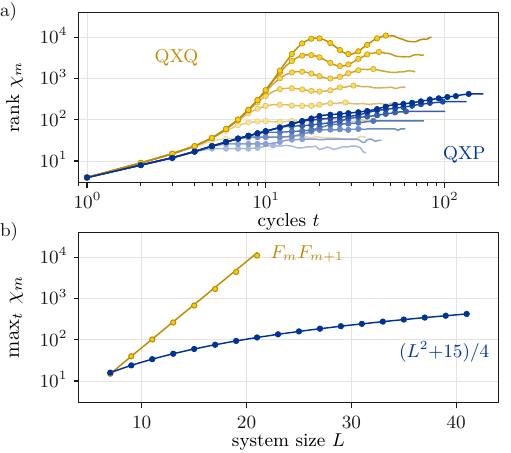}
    \caption{\textbf{Operator Schmidt rank for the permutation gate.} \textbf{(a)} Operator Schmidt rank $\chi_m$ of $\hat U_C^t$ at the central cut, $m=(L+1)/2$, for $\hat V=\hat X$ at $L=9,11,\dots,21$ (QXQ) and $L=9,11,15,19,25,33,41$ (QXP), light to dark, as in Fig.~1(b) of the main text. \textbf{(b)} Maximum of $\chi_m$ over $t\le4L$, with $F_mF_{m+1}$ and $(L^2+15)/4$ (lines). The QXP rank reaches its bound at every $L$, whereas the QXQ rank falls below $F_mF_{m+1}$ from $L=11$ on.}
    \label{sm:fig:X}
\end{figure}

For $\hat V = \hat H$ and $\hat V = \hat X$, we can compute exact ranks. The ranks shown in Fig.~1 of the main text and in \cref{sm:fig:X} involve no singular-value truncation. By \cref{sm:eq:segment}, the outer factors $\hat X_a$ and $\hat Y_b$ act on orthogonal subspaces for different $a$ and $b$ and need not be known. Splitting each kink state at the cut, $\ket{x}_{ab}=\ket{\lambda}_{a\dots m}\ket{\mu}_{m+1\dots b}$, the rank of case (iii) of \cref{sm:eq:cases} is that of the matrix $\bra{\lambda\mu}\hat G_{ab}\ket{\lambda'\mu'}$ with rows $(a\lambda\lambda')$ and columns $(b\mu\mu')$, which contains only single-kink propagators. The factors of cases (i) and (ii) are expanded in the same left and right operator bases, which adds one row and one column, so that the rank of the resulting matrix is $\chi_m$ itself. The result has $\mathcal O(L^3)$ rows instead of the $4^m$ operators on the $m$ sites left of the cut. For QVQ the same construction applies with the frozen 00 pairs in place of the walls and with all words without 00 in place of the kink states, which gives $F_mF_{m+1}$ operators on the shorter side of the central cut and hence the bound $\chi_m\le F_mF_{m+1}$. For $\hat V=\hat H$ all matrix elements lie in $\mathbb Z[1/\sqrt2]$, and for $\hat V=\hat X$ in $\{0,1\}$. We therefore compute the rank by Gaussian elimination over the integers modulo a prime $p\equiv7\bmod 8$, in which $\sqrt2$ exists and every operation is exact, a standard method of computer algebra \cite[Chap.~5]{von_zur_gathen_modern_2013} also used for the reduction of Feynman integrals \cite{von_manteuffel_novel_2015}. Reduction modulo $p$ can only lower the rank, so wherever the result reaches the bound it proves the value. Below the bound, the arithmetic result is a lower bound, and it is the exact rank unless every nonzero minor of the size of the exact rank vanishes modulo $p$. We repeat the calculation with a second prime and find the same rank at every point. For $L\le11$, the ranks also agree at every $t\le3L$ with those of the full $2^L\times2^L$ matrix in double precision, where kept and discarded singular values differ by more than nine orders of magnitude.

For $\hat V=\hat H$ (Fig.~1 of the main text), the rank reaches its bound and stays there at all later times computed. The permutation gate $\hat V=\hat X$, for which the circuit is a classical reversible automaton, is shown in \cref{sm:fig:X}. For QXP, $\chi_m$ reaches $(L^2+15)/4$ at every $L\le41$, but it rises in plateaus and needs about twice as many cycles as for $\hat H$. For QXQ it is bounded by $F_mF_{m+1}$ but stays below it from $L=11$ on. The quadratic bound is thus reached for both the Hadamard and the permutation gate, whereas the Fibonacci bound requires nonpermutation gates.

Counting the singular values of the MPO in double precision, above a cutoff relative to the largest one, does not give the rank for larger $L$, since the smallest of the $\chi_m$ singular values drop below $10^{-16}$ of the largest. For example, at $L=41$ and $t=71$, where $\chi_m=424$ first reaches the bound, a cutoff of $10^{-14}$ retains only $255$ singular values. This concerns only the rank, since the entanglement entropy is insensitive to such small values.

Besides $\chi_m$, we compute the operator entanglement entropy \cite{zanardi_entangling_2000,zanardi_entanglement_2001,bandyopadhyay_entangling_2005,prosen_is_2007,prosen_operator_2007,musz_unitary_2013,hahn_eigenstate_2024}, i.e., the entanglement entropy $S_{\rm op}$ of the normalized Choi state $|\hat U\rangle\rangle/2^{L/2}$ across the cut. Over the full Hilbert space, it is $\mathcal{O}(1)$ for QVP and QVQ with any gate. This follows from a short argument on the walls. Let $D$ be the number of sites between the cut and the last wall to its left (the last frozen 00 pair for QVQ). $D$ depends only on the left half and is conserved, so the Choi state splits into orthogonal blocks with weights $p_D$ given by the fraction of basis states with this value. In each block, the part of the chain beyond that wall factorizes off on the left side [\cref{sm:eq:segment}], and the remaining left part lies in a space of dimension $n_D^2$, where $n_D$ is the number of allowed configurations of the $D$ sites, $n_D=D+1$ for QVP and $F_{D+1}$ for QVQ. Since the blocks have orthogonal supports, $S_{\rm op}=H(p)+\sum_Dp_DS(\rho_D)$, with $H(p)=-\sum_Dp_D\ln p_D$ the Shannon entropy of the block weights and $S(\rho_D)\le2\ln n_D$ the entropy of block $D$, so that
\begin{equation}
S_{\rm op}\le-\sum_Dp_D\ln p_D+2\sum_Dp_D\ln n_D,
\label{sm:eq:entropybound}
\end{equation}
with $p_D=(D+1)/2^{D+2}$ for QVP and $F_{D+1}/2^{D+2}$ for QVQ in the bulk. Since $p_D$ decays exponentially while $\ln n_D$ grows at most linearly in $D$, both sums converge. Neither $t$ nor $L$ enters except through the cutoff $D\le m$, so that the right-hand side is bounded by its value for $L\to\infty$, namely $3.67$ (QVP) and $5.83$ (QVQ). The Choi state weights all basis states equally, so walls appear at finite density and long active regions at the cut are exponentially rare. For $\hat V=\hat H$, the maximum over $t\le3L$ at the central cut reaches about $1.82$ (QHP, $L\le21$) and $2.9$ (QHQ, $L\le19$). The entropy therefore does not resolve the difference in $\chi_m$, which measures the worst case over all states.

\section{Single-kink dispersion relation}
\label{sm:sec:dispersion}

\begin{figure}[tbhp]
  \centering
  \includegraphics{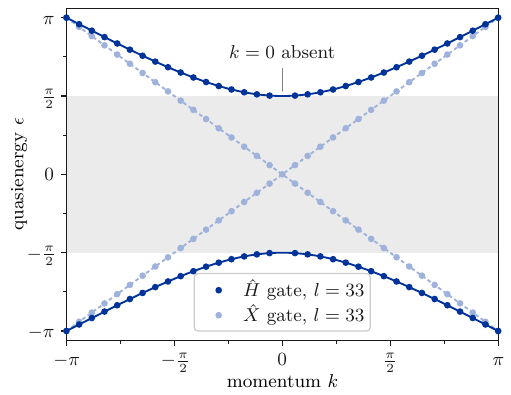}
  \caption{\textbf{Single-kink dispersion relation.} Quasienergy $\epsilon$ against momentum $k$ for $\hat V=\hat H$ and $\hat V=\hat X$. Lines show \cref{sm:eq:dispersion} and dots the exact quasienergies of a segment of length $l=33$, each placed at $k=\pm2\pi n/(l+1)$ with integer $n$. The band of $\hat H$ has a gap (gray), whereas that of $\hat X$ is linear and gapless. For $\hat H$, there is no band state at $k=0$, and the remaining level is the dark state at $\epsilon=0$ with purely imaginary momentum. For $\hat X$, the uniform dark state is the level at $k=\epsilon=0$.}
  \label{sm:fig:dispersion}
\end{figure}

Within a segment, the controls of the gate on site $i$ are satisfied only by the kink states $\ket{i-1}$ and $\ket{i}$. As in the main text, the gate therefore acts as $\hat V=e^{i\alpha}\hat R$ with $\hat R=\begin{psmallmatrix}a&-\bar b\\ b&\bar a\end{psmallmatrix}\in SU(2)$ on the basis $(\ket{i-1},\ket{i})$ and as the identity on all other kink states. We solve the eigenvalue problem $\hat u_s\ket{\psi}=e^{-i\epsilon}\ket{\psi}$ of one cycle, with $\ket{\psi}=\sum_x\psi(x)\ket{x}$ and quasienergy $\epsilon$.

\emph{Bulk dispersion.} One cycle applies the gates on even and then on odd sites. Away from the walls, $\hat u_s$ is invariant under shifts by two positions and we define a two-site unit cell $(2n,2n+1)$. We use the Bloch ansatz $\psi(2n)=e^{ikn}c_0$, $\psi(2n+1)=e^{ikn}c_1$, with amplitudes $c_0$ and $c_1$. The gates on odd $i$ act within a cell and those on even $i$ connect neighboring cells, so that the eigenvalue equation becomes $\hat u_s(k)(c_0,c_1)^T=e^{-i\epsilon}(c_0,c_1)^T$ with
\begin{align}
\hat u_s(k)=e^{2i\alpha}\begin{pmatrix}a&-\bar b\\ b&\bar a\end{pmatrix}\begin{pmatrix}\bar a&b\,e^{-ik}\\ -\bar b\,e^{ik}&a\end{pmatrix}.
\label{sm:eq:bloch}
\end{align}
The opposite layer order exchanges the two factors and leaves the spectrum unchanged. The eigenvalues of $\hat u_s(k)$ are $e^{2i\alpha}e^{\pm i(\epsilon+2\alpha)}$, and taking the trace gives the dispersion relation
\begin{align}
\cos(\epsilon+2\alpha)=|a|^2+|b|^2\cos(k-2\arg b),
\label{sm:eq:dispersion}
\end{align}
or equivalently, using $|a|^2+|b|^2=1$,
\begin{align}
\sin\frac{\epsilon+2\alpha}{2}=\pm|b|\sin\frac{k-2\arg b}{2}.
\label{sm:eq:dispersion_half}
\end{align}
The band $|\epsilon+2\alpha|\le2\arcsin|b|$ is centered at $-2\alpha$ and leaves a gap around $\epsilon=\pi-2\alpha$ that closes only for anti-diagonal gates, $|b|=1$ [\cref{sm:fig:dispersion}]. With $k'=k-2\arg b$, the group velocity in unit cells per cycle obeys
\begin{align}
\left|\frac{\mathrm d\epsilon}{\mathrm dk}\right|=\frac{|b|\,|\cos(k'/2)|}{\sqrt{1-|b|^2\sin^2(k'/2)}}\le|b|.
\end{align}
Its maximum at the band center $k'=0$ corresponds to $2|b|$ sites per cycle. For anti-diagonal gates, the dispersion is linear, and the kink moves without spreading at two sites per cycle.

\emph{Dark state.} If a non-diagonal $\hat V$ has a unit eigenvalue with eigenvector $\ket{s}\propto\ket{0}+r\ket{1}$, it can be written as $\hat V=\mathds{1}+(\mu-1)\ket{s^\perp}\bra{s^\perp}$, with $\mu\neq1$ its second eigenvalue, $\ket{s^\perp}\propto\ket{0}-q\ket{1}$ and $q=\bar r^{-1}$. Within a segment, the gates then act as $g_i=\mathds{1}+(\mu-1)\,e_i$, where $e_i=\ket{v_i}\bra{v_i}$ and
\begin{align}
    \ket{v_i}=\frac{\ket{i-1}-q\ket{i}}{\sqrt{1+|q|^2}}.
\label{sm:eq:vi}
\end{align}
A state is invariant under every gate if and only if it is orthogonal to all $\ket{v_i}$, $i=1,\dots,l$. These are $l$ linearly independent vectors in the $(l+1)$-dimensional kink space, so that there is exactly one such state, the dark state of the main text,
\begin{align}
\ket{d}=\mathcal N^{-1/2}\sum_{x=0}^{l}r^x\ket{x},\qquad \mathcal{N}=\sum_{x=0}^{l}|r|^{2x},
\label{sm:eq:dark}
\end{align}
with $e_i\ket{d}\propto r^{i-1}(1-\bar q r)\ket{v_i}=0$. It is thus stationary for any segment length and gate order.

In the spectrum, $\ket{d}$ is the Bloch solution with $\epsilon=0$, $c_1/c_0=r$ and $e^{ik}=r^2$, i.e., with $\mathrm{Im}\,k=-2\ln|r|$. For $|r|<1$ ($|r|>1$), it lies in the gap and is localized at the left (right) wall, as for $\hat H$ with $\mu=-1$ and $r=\sqrt2-1$. For $|r|=1$, as for $\hat X$, it is uniform and lies at the band edge.

Across a cut between sites $m$ and $m+1$ of the segment, the kink states with $x\leq m$ share the right part $\ket{0^{l-m}}$ and those with $x>m$ the left part $\ket{1^m}$. For $l\geq2$, $\ket{d}$ has Schmidt rank 2 at every internal cut and is thus entangled, which is the basis of the quantum fragmentation in \cref{sm:sec:segment}.

\section{Bond and commutant algebras}

\subsection{Definitions}
As in the main text, the bond algebra $\mathcal{A}_0=\langle\langle\{g_i\}\rangle\rangle$ is generated by the individual gates $g_i=\hat U_i$, and its commutant $\mathcal{C}_0=\{O\,|\,[O,g_i]=0\ \forall i\}$ collects the operators conserved gate by gate \cite{moudgalya_hilbert_2022}. Both jointly block-diagonalize the Hilbert space as $\mathcal{H}=\bigoplus_\lambda\mathbb{C}^{d_\lambda}\otimes\mathbb{C}^{D_\lambda}$, with multiplicities $d_\lambda$ and block dimensions $D_\lambda$, so that $\dim\mathcal{C}_0=\sum_\lambda d_\lambda^2$. Fragmentation is the statement that this dimension grows exponentially with $L$. It is classical if a maximal Abelian subalgebra of the commutant is diagonal in a product basis, and called quantum fragmentation otherwise \cite{li2023hilbert}. The commutant itself is Abelian if and only if all $d_\lambda=1$, which does not exclude quantum fragmentation \cite{li2023hilbert}. We use the open chain with virtual neighbors in $\ket{0}$ throughout.

\subsection{Single segment}
\label{sm:sec:segment}
With $\hat V$ having a unit eigenvalue, the gates of a segment of length $l\geq1$ are $g_i=\mathds{1}+(\mu-1)e_i$ with $e_i=\ket{v_i}\bra{v_i}$ [\cref{sm:eq:vi}], where $\ket{v_i}\propto\ket{1^{i-1}}\otimes(\ket{0}-q\ket{1})\otimes\ket{0^{l-i}}$ is itself a product state. Then $\langle\langle\{g_i\}\rangle\rangle=\langle\langle\{e_i\}\rangle\rangle$, and all generators $e_i$ annihilate the dark state $\ket{d}$. The bond algebra over a segment $\mathcal{A}_\mathrm{seg}\cong M_l(\mathbb{C})\oplus\mathbb{C}$ thus acts irreducibly on the active subspace $\mathcal{K}_\perp=\mathrm{span}\{\ket{v_1},\dots,\ket{v_l}\}$, the orthogonal complement of $\ket{d}$ in the kink space $\mathcal{K}\equiv\mathcal{K}_{ab}$ of the segment, and trivially on $\ket{d}$, with commutant $\mathcal{C}_\mathrm{seg}=\mathrm{span}\{\Pi_\perp,\ket{d}\bra{d}\}$, spanned by the projectors onto the active and the dark subspaces, where $\Pi_\perp=\Pi_\mathcal{K}-\ket{d}\bra{d}$ and $\Pi_\mathcal{K}$ projects onto $\mathcal{K}$. The action on $\mathcal{K}_\perp$ is irreducible, since neighboring $\ket{v_i}$ overlap and the products $e_ie_{i+1}\cdots e_j\propto\ket{v_i}\bra{v_j}$ thus connect all of them.

Without a unit eigenvalue, each gate instead contributes the projectors onto both eigenvectors of $\hat V$. For $l\geq2$, these vectors span $\mathcal{K}$ and those of neighboring pairs overlap, so that the action on all of $\mathcal{K}$ is irreducible and the segment carries no conserved quantity apart from its walls. For $l=1$, the single gate conserves its two spectral projectors, with or without a unit eigenvalue.

With a unit eigenvalue, the same bond algebra is generated by the terms of the Hamiltonian $\sum_iJ_ie_i$, an instance of the rank-deficient generators that underlie quantum fragmented Hamiltonians \cite{zhou_quantum_2026,han_quantum_2026}. As in the quantum fragmented Temperley-Lieb (TL) models \cite{moudgalya_hilbert_2022}, the $e_i$ satisfy $e_i^2=e_i$, $e_ie_{i\pm1}e_i=\delta^{-2}e_i$ and $[e_i,e_j]=0$ for $|i-j|\geq2$, with $\delta=|q|+|q|^{-1}$. However, since a segment hosts only a single kink, they obey the stronger relation $e_ie_j=0$ for $|i-j|\geq2$. The algebra $\mathcal{A}_\mathrm{seg}$ is thus only the one-cup quotient of the TL algebra on $l+1$ sites, of dimension $l^2+1$, and acts as in the one-magnon sector of the $q$-deformed XXZ chain. While the full TL models have a number of irreducible representations that grows with system size, with exponentially large multiplicities \cite{moudgalya_hilbert_2022}, only $\mathcal{K}_\perp$ and $\ket{d}$ remain here, each with multiplicity one. The exponential growth of the commutant instead comes from the number of independent segments.

\subsection{Full chain}
Over the full chain, the bare commutant $\mathcal{C}_0$ additionally contains coherences between blocks of different wall configurations on which all gates act identically. We remove them by adjoining the strictly local and conserved wall projectors, as done for the on-site fields of the $t$--$J_z$ model in Ref.~\cite{moudgalya_hilbert_2022} and equivalent to working within the classical Krylov sectors as in Ref.~\cite{zhou_quantum_2026}, including the one on the bond between the virtual site $s_0$ and the first site, $\ket{1}\bra{1}_1$, which distinguishes a leading run of zeros from a segment starting at the boundary. The bond algebra restricted to a sector with walls $\{w\}$ and $n_w$ segments of length $l_j\geq1$, with $j=1,\dots,n_w$, then factorizes into $2^{n_w}$ blocks
\begin{align}
    \mathcal{A}|_{\{w\}}=\bigotimes_{j=1}^{n_w}\left(M_{l_j}(\mathbb{C})\oplus\mathbb{C}\right)\cong\bigoplus_{\sigma\subseteq\{1,\dots,n_w\}}M_{D_\sigma}(\mathbb{C}),
\label{sm:eq:blocks}
\end{align}
where $D_\sigma=\prod_{j\in\sigma}l_j$ and each block is labeled by $\lambda=(\{w\},\sigma)$, with $\sigma$ the subset of active segments. The resulting commutant $\mathcal{C}=\mathrm{span}\{\Pi_{\{w\},\sigma}\}$, spanned by the block projectors $\Pi_{\{w\},\sigma}=\Pi_{\{w\}}\bigotimes_{j\in\sigma}\Pi_{\perp,j}\bigotimes_{j\notin\sigma}\ket{d_j}\bra{d_j}$, is Abelian with $d_\lambda=1$ and grows as $\dim\mathcal{C}\sim1.839^L$, with $1.839$ the tribonacci constant. Since every block with a dark segment of length $l\geq2$ projects onto an entangled state, no product basis diagonalizes $\mathcal{C}$, and the Floquet-QVP model is quantum fragmented despite its Abelian commutant. Without a unit eigenvalue, only single-site segments contribute non-trivial factors, namely the spectral projectors of $\hat V$, which are diagonal in a product basis, so that the fragmentation is classical with $\dim\mathcal{C}\sim1.722^L$.

We briefly give the counting arguments as in \cref{sm:sec:counting}. Since $d_\lambda=1$, $\dim\mathcal C$ is the number of blocks, $\dim\mathcal C=\sum_{\{w\}}\prod_jf(l_j)$, with $f(l)$ the number of blocks contributed by a segment of length $l$. This is the generating function \cref{sm:eq:genfun} of \cref{sm:sec:counting} with the weights $f$ of the commutant in place of $f\equiv1$. With a unit eigenvalue, $f(0)=1$ and $f(l\geq1)=2$, so $F(x)=(1+x)/(1-x)$ and
\begin{align}
\sum_{L\geq0}\dim\mathcal C(L)\,x^{L+1}&=\frac{1}{1-x-x^2-x^3}-1\\
&=x+2x^2+4x^3+7x^4+\dots,
\end{align}
which generates the tribonacci numbers $\dim\mathcal C(L)=a(L+3)$ with $a(L)=a(L-1)+a(L-2)+a(L-3)$ the sequence A000073 \cite{oeis_A000073}, so that $\dim\mathcal C\sim1.839^L$, where the base is the tribonacci constant, the real root of $z^3-z^2-z-1=0$. Without a unit eigenvalue, only $l=1$ contributes two blocks, so $F(x)=1/(1-x)+x$ and
\begin{align}
\sum_{L\geq0}\dim\mathcal C(L)\,x^{L+1}&=\frac{1}{1-x-x^2-x^3+x^4}-1\\
&=x+2x^2+4x^3+6x^4+\dots,
\end{align}
which generates $\dim\mathcal C(L)=a(L+4)$ with $a(L)=a(L-1)+a(L-2)+a(L-3)-a(L-4)$ the sequence A116732 \cite{oeis_A116732} with growth rate given by the largest real root $z\approx1.722$ of $z^4-z^3-z^2-z+1=0$.

\subsection{Strong quantum fragmentation}
\label{sm:sec:strong}
We follow the definition of Ref.~\cite{zhou_quantum_2026}, evaluated in the largest classical Krylov sector. Consider first any wall configuration $\{w\}$ with $n_w$ segments of length $l_j\geq1$. The states annihilated by all generators $g_i-\mathds{1}$ form the entangled frozen subspace $\mathcal{K}_\mathrm{EFS}$, and its complement $\mathcal{K}_q$ in the sector is called the mobile quantum Krylov subspace. The quantum fragmentation is strong if the largest irreducible block of $\mathcal{K}_q$ occupies a vanishing fraction $D_\mathrm{max}/D_q\to0$ of $D_q=\dim\mathcal{K}_q$ for $L\to\infty$, and weak if this fraction remains finite.

Here, $\mathcal{K}_\mathrm{EFS}$ is spanned by the fully dark state $\bigotimes_j\ket{d_j}$, which is entangled if any $l_j\geq2$. Then $\mathcal{K}_q$ consists of the remaining $2^{n_w}-1$ blocks with $\sigma\neq\emptyset$. The largest one has all segments active, so that
\begin{align}
\frac{D_\mathrm{max}}{D_q}=\frac{\prod_jl_j}{\prod_j(l_j+1)-1}.
\label{sm:eq:strong}
\end{align}
For a single segment, the fraction is 1, since $\mathcal{K}_q=\mathcal{K}_\perp$ is irreducible. For several segments, the factors $l_j/(l_j+1)<1$ multiply. In the largest classical sector, where $l_j=3$ up to a few segments of length 2 (\cref{sm:sec:packing}), $D_q\sim4^{L/5}$ and $D_\mathrm{max}\sim3^{L/5}$, so that the fraction vanishes as $(3/4)^{L/5}$. The Floquet-QVP model with a unit eigenvalue is thus strongly quantum fragmented.

In contrast to the TL model of Ref.~\cite{zhou_quantum_2026}, where $\mathcal{K}_q$ splits into blocks with multiplicities $d_\lambda>1$, all blocks here have $d_\lambda=1$. To our knowledge, this is the first example of strong quantum fragmentation with an Abelian commutant, showing that strong quantum fragmentation does not require a non-Abelian commutant. Here it results from independent segments rather than from the representation theory of the commutant, as in the TL models.

\subsection{Mazur bounds}
\label{sm:sec:mazurX}
The conserved part of an observable $\hat O$ is its orthogonal projection $\mathcal P(\hat O)$ onto the bare commutant $\mathcal C_0$, with respect to the inner product $\mathrm{tr}(\hat A^\dagger\hat B)/2^L$. Since it does not decay, the infinite-temperature autocorrelation $C_O(t)=\mathrm{tr}[\hat O(t)\hat O]/2^L$, with $\mathrm{tr}\,\hat O^2=2^L$, obeys the Mazur bound \cite{mazur_non-ergodicity_1969,suzuki_ergodicity_1971,moudgalya_hilbert_2022}
\begin{align}
\lim_{T\to\infty}\frac{1}{T}\sum_{t=1}^{T}C_O(t)\geq M(\hat O)=\frac{\mathrm{tr}[\mathcal{P}(\hat O)^2]}{2^L}
\label{sm:eq:mazur}
\end{align}
for every circuit built from the gates in a fixed order, and for the average over random gate orders. For a diagonal observable such as $\hat Z_i$, the coherences of $\mathcal C_0$ between different wall configurations drop out, and the mutually orthogonal block projectors $P=\Pi_{\{w\},\sigma}$ of $\mathcal C$ give $M(\hat Z_i)=2^{-L}\sum_P\mathrm{tr}(\hat Z_iP)^2/\mathrm{tr}\,P$.

$M(\hat Z_i)$ admits a closed form. Let site $i$ be at position $p$ of a segment of length $l$. On the kink states $\ket{x}$ of the segment, $\hat Z_i=+1$ for $x<p$, where site $i$ is empty, and $-1$ otherwise. The trace over the kink space,
\begin{align}
S\coloneqq\mathrm{tr}(\hat Z_i\Pi_\mathcal{K})=2p-l-1,
\end{align}
counts the kink positions with site $i$ empty minus those with site $i$ occupied, so that $S/(l+1)$ is the mean of $\hat Z_i$ over the segment. Its value in the dark state follows from \cref{sm:eq:dark} as
\begin{align}
s\coloneqq\bra{d}\hat Z_i\ket{d}=2\,\frac{1-|r|^{2p}}{1-|r|^{2(l+1)}}-1,
\end{align}
i.e., the probability of site $i$ being empty in $\ket{d}$ minus that of it being occupied. Within the segment, $\mathcal P$ replaces $\hat Z_i$ by its means $s$ in the dark state and $(S-s)/l$ in the active subspace, $s\ket{d}\bra{d}+\frac{S-s}{l}\Pi_\perp$.
Its squared norm per state of the segment is
\begin{align}
m_\mathrm{c}=\frac{S^2}{(l+1)^2},\qquad m_\mathrm{d}=m_\mathrm{c}+\frac{1}{l}\left(s-\frac{S}{l+1}\right)^2
\label{sm:eq:mazurZ}
\end{align}
for the walls alone ($m_\mathrm{c}$) and with the dark states ($m_\mathrm{d}$), respectively. For $l=1$, where $S=0$, the two projectors are the spectral projectors of $\hat V$, with or without a unit eigenvalue, and $m=s^2$. A frozen site has $m=1$, and each wall configuration with $D=\prod_j(l_j+1)$ states contributes $D\,m/2^L$ to $M(\hat Z_i)$.

In the bulk, the sum over wall configurations reduces to a sum over segment lengths. A uniformly random bitstring splits uniquely into blocks of $l+2$ sites, a frozen $01$ wall followed by a segment of length $l\geq0$, each with probability $(l+1)/2^{l+2}$. Their mean length is $4$, so that a bulk site lies at a given position of a block of length $l$ with probability $(l+1)/2^{l+4}$, and
\begin{align}
M(\hat Z_i)\xrightarrow{L\to\infty}\sum_{l\geq0}\frac{l+1}{2^{l+4}}\Big[2+\sum_{p=1}^{l}m_{l,p}\Big].
\label{sm:eq:mazurbulk}
\end{align}
With $m_\mathrm{c}$ throughout, the wall projectors alone give $M_\mathrm{c}=7/12$. The spectral projectors of the segments with $l=1$ add $s^2/16$, which gives $M_{l=1}$, the full bound without a unit eigenvalue. With a unit eigenvalue, $m_\mathrm{d}$ holds for every $l$ and gives $M_\mathrm{d}$. For $\hat V=\cos\theta\,\hat Z+\sin\theta\,\hat X$, $r=\tan(\theta/2)$ and $s=\cos\theta$ for $l=1$, so that
\begin{align}
M_{l=1}&=\frac{7}{12}+\frac{\cos^2\theta}{16},\\
M_\mathrm{d}&=\frac{7}{12}+\sum_{l\geq1}\frac{l+1}{l\,2^{l+2}}\nonumber\\&\quad\times\sum_{p=1}^{l}\left(\frac{1-\tan^{2p}(\theta/2)}{1-\tan^{2(l+1)}(\theta/2)}-\frac{p}{l+1}\right)^2.
\label{sm:eq:mazurtheta}
\end{align}
For $\hat H$, they evaluate to $M_\mathrm{c}\approx0.583$, $M_{l=1}\approx0.615$ and $M_\mathrm{d}\approx0.719$, which the simulation in Fig.~3(c) of the main text, the average over the bulk sites $6$ to $16$ at $L=21$, reproduces. As $\theta$ increases from $0$ to $\pi/2$, $M_\mathrm{d}$ and $M_{l=1}$ decrease to $7/12$ [Fig.~3(c) of the main text]. At $|r|=1$, as for $\hat V=\hat X$, the dark state is uniform, $s=S/(l+1)$, and $m_\mathrm{d}=m_\mathrm{c}$, so that the dark states are conserved but invisible in $\hat Z_i$. The excess of $M_\mathrm{d}$ thus measures the bias of $\ket{d}$ in the measurement basis rather than its presence, and it is largest for $\theta\to0$, where $\ket{d}\to\ket{0^l}$ becomes a product state.

\begin{figure}[tbhp]
  \centering
  \includegraphics{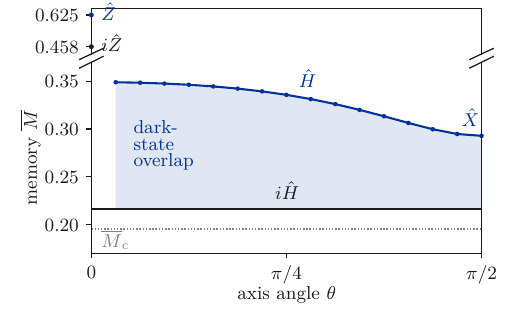}
  \caption{\textbf{Basis-independent memory.} Mazur bound $\overline M$ averaged over $\hat X_i$, $\hat Y_i$ and $\hat Z_i$ against the axis angle $\theta$ of $\hat V=\cos\theta\,\hat Z+\sin\theta\,\hat X$ (blue, with dark states) and $i\hat V$ (black, without), from the numerical projection onto $\mathcal C_0$ ($L=21$, bulk average, dots at $\theta=k\pi/32$). Without a unit eigenvalue, $\overline M$ lies $1/48$ above the value $\overline M_\mathrm{c}$ of the wall projectors $\Pi_{\{w\}}$ alone (dotted) for every $\theta$. Unlike $M(\hat Z_i)$ in Fig.~3(c) of the main text, the dark-state excess remains finite at $\hat X$. At $\theta=0$, the gate is diagonal, every bitstring is frozen, and the bound jumps to $15/24$ for $\hat Z$ and $11/24$ for $i\hat Z$.}
  \label{sm:fig:mazuravg}
\end{figure}

Averaging over the three Pauli operators, $\overline{M}_i=\frac{1}{3}\sum_{\hat\sigma=\hat X,\hat Y,\hat Z}M(\hat\sigma_i)$, gives a bound independent of the local measurement basis. Since $\hat X_i$ and $\hat Y_i$ change the walls, they also overlap with coherences of $\mathcal C_0$ between wall configurations, such as $\ket{d}\bra{f}$, with $\ket{f}$ a frozen product state or a dark state of another wall configuration, both invariant under every gate, and we evaluate $\overline M$ numerically [\cref{sm:fig:mazuravg}]. Without a unit eigenvalue, only the segments with $l=1$ add to the walls. Their spectral projectors $\frac{1}{2}(\mathds{1}\pm\boldsymbol n\cdot\boldsymbol\sigma)$ give $\sum_{\hat\sigma}M(\hat\sigma_i)=|\boldsymbol n|^2=1$ for any gate, and a bulk site lies in such a segment, $01\ast01$, with probability $1/16$, so that $\overline M$ exceeds the walls-only value by $1/48$ for every $i\hat V$. With a unit eigenvalue, the dark states increase $\overline M$ further for every $\theta$, and leave an excess also for $\hat V=\hat X$, where $M(\hat Z_i)$ shows none.

\bibliography{references}